\documentclass[journal]{IEEEtran}
\usepackage{cite}
\usepackage{amsmath,amssymb,amsfonts,graphicx}
\usepackage{booktabs}
\usepackage{multirow}
\usepackage[caption=false,font=footnotesize]{subfig}
\usepackage{bm}
\usepackage[table]{xcolor}
\usepackage{placeins}
\usepackage{capt-of}
\usepackage{fontawesome5}
\definecolor{plumPink}{HTML}{C71585}
\definecolor{tableGain}{HTML}{096653}
\definecolor{tableCost}{HTML}{A34627}
\definecolor{tableReference}{HTML}{EAF1F6}
\usepackage[colorlinks=true,allcolors=plumPink]{hyperref}

\newcommand{\tablelayout}{%
  \footnotesize
  \renewcommand{\arraystretch}{1.10}%
  \setlength{\tabcolsep}{3pt}}
\newcommand{\tablegroupsep}{\noalign{%
  \vskip 1.5pt{\color{black!50}\hrule height 0.35pt}\vskip 1.5pt}}
\newcommand{\tablegain}[1]{\textcolor{tableGain}{#1}}
\newcommand{\tablecost}[1]{\textcolor{tableCost}{#1}}
\makeatletter
\newcommand{\tablereferencerow}{\noalign{%
  \color{tableReference}%
  \hrule height\dimexpr\ht\@arstrutbox+\dp\@arstrutbox\relax
  \kern-\dimexpr\ht\@arstrutbox+\dp\@arstrutbox\relax}}
\makeatother
\newcommand{\tablenote}[1]{\par\smallskip\parbox{\columnwidth}{\raggedright\scriptsize #1}}

\hypersetup{
  pdftitle={OSD-JSCC-P: Progressive Joint Source-Channel Coding with One-Step Diffusion},
  pdfauthor={Shunpu Tang and Qianqian Yang}
}
\begin{document}
\makeatletter
\let\makeSupplementTitle\maketitle
\let\originalTitleBlock\@maketitle
\makeatother
\begingroup\hypersetup{pdfview=Fit}\pdfbookmark[0]{Main Paper}{mainpaper}\endgroup

\title{OSD-JSCC-P: Progressive Joint Source--Channel Coding with One-Step Diffusion}

\author{Shunpu~Tang and Qianqian~Yang%

\thanks{A preliminary version of this work has been submitted to the IEEE International Conference on Communications (ICC)~\cite{tang2026osdjscc}.}%

\thanks{This work is partly supported by the National Key R\&D Program of China under Grant No. 2024YFE0200802, partly by NSFC under Grant Nos. 62293481, 62201505 and 625B2165.}
\thanks{Code is available at \href{https://github.com/tangshunpu/OSD-JSCC}{\faGithub\hspace{0.35em}\texttt{github.com/tangshunpu/OSD-JSCC}}.}
\thanks{S. Tang and Q. Yang are with the College of Information Science and Electronic Engineering, Zhejiang University, Hangzhou, China (e-mail: \{tangshunpu, qianqianyang20\}@zju.edu.cn).}%

}

\maketitle

\begin{abstract}

Neural joint source--channel coding (JSCC) enables efficient wireless image transmission, yet methods optimized for pixel-wise distortion often produce overly smooth reconstructions under limited bandwidth. Although diffusion-based JSCC improves perceptual quality, existing methods incur high decoding latency and offer limited rate flexibility. To address these limitations, we propose OSD-JSCC-P, a progressive JSCC framework that supports multiple transmission rates with a single encoding pass and reconstructs images in a single diffusion step. Specifically, a signal-to-noise ratio (SNR)-adaptive JSCC encoder maps latent features extracted by the variational autoencoder (VAE) of a pretrained diffusion model into a sequence of independently power-normalized layers, thereby enabling rate adaptation by varying the number of sequentially transmitted layers. At the receiver, a rate- and SNR-aware JSCC decoder uses any number of layers received so far to estimate the latent features, which are then refined in a single denoising step with adaptive strength before VAE decoding. Moreover, we introduce a three-stage multi-rate training strategy with low-rank adaptation to enhance perceptual quality across different transmission rates. Simulations show that a single OSD-JSCC-P model outperforms baselines in perceptual quality across six channel bandwidth ratios from $1/768$ to $1/48$, achieving a $48\times$ decoding speedup over DiffJSCC. Furthermore, we develop, to the best of our knowledge, the first real-time diffusion-based JSCC prototype using software-defined radios, where a lightweight variant of OSD-JSCC-P achieves an end-to-end latency of 38~ms while retaining significant over-the-air perceptual gains.

\end{abstract}

\begin{IEEEkeywords}
Joint source--channel coding, diffusion models, progressive transmission, rate adaptation, image transmission, semantic communications
\end{IEEEkeywords}

\section{Introduction}

Conventional wireless image transmission typically follows separate source and channel coding (SSCC) designs~\cite{xie2026media}. Specifically, an image is first compressed into a bitstream using a classical codec, such as BPG or H.266/VVC, or a learned codec, followed by channel coding, such as a low-density parity-check (LDPC) or polar code, to protect the bitstream against channel errors. Although Shannon's separation theorem~\cite{shannon1948mathematical} establishes the asymptotic optimality of this architecture, practical systems operate with finite blocklengths and stringent latency constraints, limiting the performance of SSCC in practice.
 Moreover, time-varying wireless channels make it difficult to match the coding rate to the instantaneous channel conditions. A conservative coding rate reduces bandwidth utilization, while an aggressive rate can leave uncorrected bit errors when the channel deteriorates. Since compressed bitstreams are highly sensitive to such errors, even a small number of residual errors may cause decoding failure, leading to a severe degradation in reconstruction quality known as the cliff effect.

To address these limitations, joint source--channel coding (JSCC) integrates source compression and channel protection into a unified mapping. Neural JSCC methods~\cite{bourtsoulatze2019deep,choi2019neural,song2020infomax,xu2022wireless,yang2024swinjscc,dai2022ntscc,wu2024mambajscc} learn source--channel mappings end to end. In particular, analog neural JSCC schemes~\cite{bourtsoulatze2019deep,xu2022wireless,yang2024swinjscc,dai2022ntscc,wu2024mambajscc} map images to continuous-valued complex channel symbols, bypassing explicit quantization and digital modulation for the main image payload. These methods enable graceful degradation in reconstruction quality as the signal-to-noise ratio (SNR) decreases and can improve transmission efficiency compared with SSCC under finite blocklength constraints. However, most existing methods are optimized to minimize pixel-level distortion, such as the mean squared error (MSE), which tends to produce overly smooth reconstructions under limited bandwidth or severe channel noise \cite{blau2019rethinking}. To improve perceptual quality, generative JSCC methods first employed generative adversarial networks (GANs)~\cite{GAN_JSCC,shu} to recover realistic textures. More recently, pretrained diffusion models~\cite{yang2024diffusion,shunpu2025enabling,wang2024diffcom} have further improved perceptual quality, especially at low channel bandwidth ratios (CBRs) and low SNRs.

\begin{figure*}[!t]
\centering
\includegraphics[width=\textwidth]{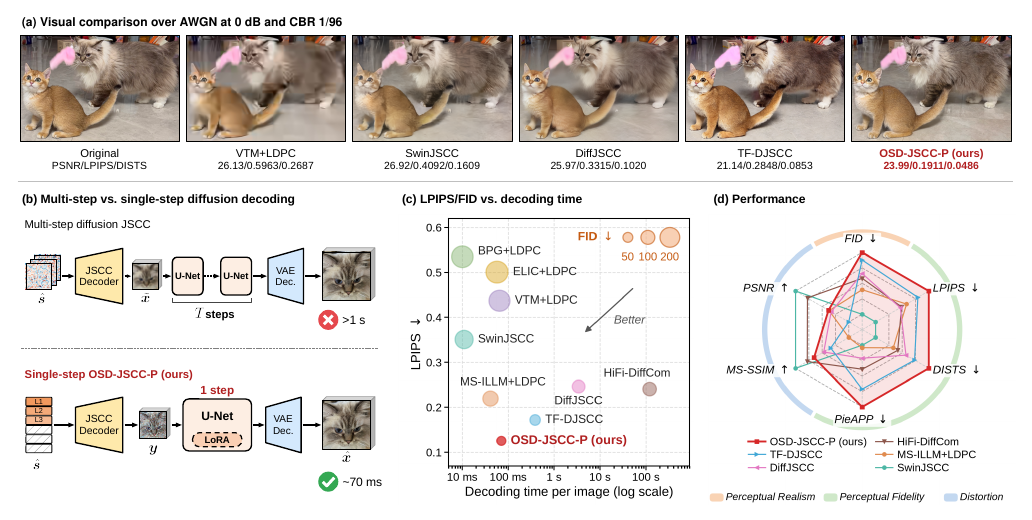}
\caption{Comparison of the proposed OSD-JSCC-P with existing methods. Panels (a) and (d) use a CBR of $1/96$. (a) Visual comparison over the AWGN channel at 0~dB. (b) Multi-step diffusion-based JSCC versus the proposed one-step progressive decoding. (c) LPIPS and FID (bubble area) versus decoding time on a single RTX Pro 6000 GPU. (d) Normalized performance on Kodak, averaged over SNRs from 0 to 18~dB.}
\label{fig:teaser}
\end{figure*}

However, existing diffusion-based JSCC schemes~\cite{yang2024diffusion,shunpu2025enabling,wang2024diffcom} typically require tens to hundreds of denoising steps per image, resulting in high decoding latency. Wireless transmission budgets also vary with scheduling and channel conditions. Rate-adaptive schemes such as SwinJSCC~\cite{yang2024swinjscc} can operate at multiple target CBRs. Progressive transmission~\cite{equitz1991successive,kurka2021bandwidth} encodes an image once into a layered codeword, allowing the transmitter to stop after any complete layer and the receiver to reconstruct the image from the received prefix. The challenge is to achieve high perceptual quality from each layer prefix with only a few denoising steps. Specifically, the decoder must adjust its refinement strength according to the SNR and the number of received layers, suppressing channel noise and restoring missing details while preserving fidelity to the transmitted image.

To address these challenges, we propose \textit{OSD-JSCC-P}, a diffusion-based JSCC framework that reconstructs images with high perceptual quality from any received prefix in a single denoising step. Specifically, we perform JSCC in the latent space of a pretrained variational autoencoder (VAE) and treat the received latent as an intermediate diffusion state, which is refined through a single U-Net pass to restore fine image details. To adapt the reconstruction to channel conditions, the proposed framework incorporates SNR information into each layer of the JSCC codec through adaptive group normalization (AdaGN)~\cite{dhariwal2021diffusion}, while content and reliability tokens extracted from the received signal guide the diffusion refinement through cross-attention.

Moreover, we design a progressive transmission scheme that maps the latent into a 32-channel codeword in a single encoding pass and partitions the codeword into six layers with independent power normalization, thereby supporting CBRs from $1/768$ to $1/48$ with a single model. The encoder is conditioned only on the SNR, ensuring that the early layers remain independent of the final transmission rate. As the layers are transmitted sequentially starting from the first layer, the received layers form a prefix of the encoded sequence. The receiver zero-pads the unreceived layers and uses both the SNR and the received rate to condition latent decoding and select the U-Net timestep, thereby enabling reconstruction from any received prefix. We train the progressive model across all six rates in three stages, first updating the JSCC codec, then fine-tuning the U-Net using low-rank adaptation (LoRA)~\cite{hu2022lora}, and finally extending LoRA fine-tuning to the VAE decoder. As shown in \autoref{fig:teaser}, the proposed OSD-JSCC-P achieves the best perceptual quality among the evaluated methods, while requiring only 70~ms to decode an image, compared with 0.38 to 120~s for multi-step diffusion baselines.

We further implement OSD-JSCC-P on a software-defined radio (SDR) prototype with a 2.4~GHz orthogonal frequency-division multiplexing (OFDM) link. To reduce inference overhead, we develop a lightweight variant, OSD-JSCC-P (tiny). Over-the-air measurements validate the perceptual gains of the proposed framework and show that the lightweight variant achieves an end-to-end latency of 38~ms with only a slight degradation in reconstruction quality relative to the full model.

The main contributions of this paper are summarized as follows:
\begin{itemize}
\item We propose OSD-JSCC-P, a latent JSCC framework that treats the reconstructed latent as an intermediate diffusion state and refines it in a single pass via caption-free semantic and reliability guidance with adaptive timestep selection.

\item We design a progressive transmission scheme spanning CBRs from $1/768$ to $1/48$ with one model. Independently power-normalized layers and asymmetric conditioning preserve prefix consistency, while three-stage multi-rate training with low-rank adaptation aligns the codec with the generative prior across all prefixes.
\item Extensive simulations on Kodak and CLIC2020 over AWGN and block Rayleigh fading channels show that OSD-JSCC-P outperforms thirteen baselines in perceptual quality while achieving a $48\times$ decoding speedup over DiffJSCC~\cite{yang2024diffusion}.

\item We build a 2.4~GHz OFDM SDR prototype, realizing the first real-time diffusion-based JSCC system to the best of our knowledge. With encoder distillation and decoder pruning, our lightweight variant OSD-JSCC-P (tiny) achieves a 38~ms median end-to-end latency with a Jetson transmitter while retaining significant over-the-air perceptual gains over existing JSCC methods.
\end{itemize}

The remainder of this paper is organized as follows. Section~\ref{sec:related} reviews related work. Section~\ref{sec:system} formulates the system model. Section~\ref{sec:method} presents the architecture and training strategy of OSD-JSCC-P, and Section~\ref{sec:deployment} describes the over-the-air SDR deployment. Section~\ref{sec:experiments} reports the simulation results, ablation studies, and over-the-air measurements, and Section~\ref{sec:conclusion} concludes the paper.

\section{Related Work}
\label{sec:related}

\subsection{Neural JSCC for Image Transmission}

Neural JSCC jointly learns source compression and channel protection through an end-to-end neural network. Bourtsoulatze~\textit{et al.}~\cite{bourtsoulatze2019deep} introduced DeepJSCC by incorporating a non-trainable channel layer into a convolutional autoencoder, enabling graceful degradation in reconstruction quality and avoiding the cliff effect of separation-based schemes. Subsequent studies\cite{xu2022wireless,dai2022ntscc, yang2024swinjscc, tang2024contrastive, wu2024mambajscc} have focused on improving feature extraction and adaptation to channel conditions. Specifically, ADJSCC~\cite{xu2022wireless} incorporates SNR information through attention modules, allowing a single model to operate under different channel conditions. SwinJSCC~\cite{yang2024swinjscc} adopts Swin transformer backbones~\cite{liu2021swin} for feature extraction, while MambaJSCC~\cite{wu2024mambajscc} employs state-space models to reduce the computational cost of global context modeling. Moreover, NTSCC~\cite{dai2022ntscc} combines nonlinear transforms with entropy modeling to allocate channel symbols according to image content. Although these methods achieve high PSNR, they are primarily optimized for distortion metrics, such as MSE and MS-SSIM, which tend to produce overly smooth reconstructions at low SNRs and low CBRs.
The proposed OSD-JSCC-P performs SNR-conditioned JSCC in the latent space of a pretrained VAE and incorporates a diffusion prior to improve perceptual quality.

\subsection{Rate-Adaptive and Progressive Transmission}

Rate-adaptive and progressive transmission schemes accommodate variations in the available transmission budget. Successive refinement~\cite{equitz1991successive} provides a theoretical foundation for encoding a source into a coarse description and subsequent refinement layers without loss of optimality for certain sources and distortion measures. For neural JSCC, the work in \cite{kurka2021bandwidth} developed a scheme that transmits codewords in blocks and allows reconstruction after each received block. Rate adaptation has also been investigated in SwinJSCC~\cite{yang2024swinjscc}, which uses a rate-conditioned mask over the channel dimension, and NTSCC~\cite{dai2022ntscc}, which controls the rate through entropy modeling. A related idea has been explored in representation learning, where nested representations preserve their utility under truncation~\cite{kusupati2022matryoshka}. However, existing rate-adaptive and progressive JSCC methods mainly rely on deterministic decoders optimized for distortion metrics. Incorporating a diffusion prior requires the receiver to adapt its refinement strength to both channel quality and the amount of received information. To this end, OSD-JSCC-P jointly conditions reconstruction on the SNR and the received rate, enabling perceptually enhanced reconstruction from any received prefix.

\subsection{Generative JSCC and One-Step Diffusion}

Generative priors have been introduced into image compression~\cite{mentzer2020high,yang2023lossy,relic2024lossy,careil2024perco} and JSCC to improve perceptual quality at low rates. Early GAN-based JSCC methods~\cite{GAN_JSCC,shu} employ adversarial learning to recover realistic textures from degraded channel observations. More recently, diffusion-based JSCC methods have further improved perceptual quality by incorporating pretrained diffusion priors. Specifically, existing approaches condition the diffusion model on a decoded image~\cite{yang2024diffusion} or denoised latent features~\cite{letafati2025conditional,shunpu2025enabling}, or guide reconstruction through posterior sampling using the received signal~\cite{wang2024diffcom,chungdiffusion}.
The work in \cite{tang2026retrieval} augments diffusion-based image reconstruction with text and reference images retrieved at the receiver.
However, these approaches typically require tens to hundreds of denoising steps per image, resulting in high decoding latency.

To reduce the computational cost of diffusion sampling, one-step models such as SD-Turbo~\cite{sauer2024adversarial} employ adversarial distillation and have been adapted to many image tasks \cite{parmar2024onestep,zhang2025stablecodec}. These applications refine a decoded representation, whereas JSCC must account for uncertainty introduced by channel noise. Moreover, progressive transmission introduces incomplete codewords, making the reliability of the received information depend on both the channel conditions and the number of received layers. Our preliminary work~\cite{tang2026osdjscc} investigated SNR-adaptive one-step reconstruction at a fixed transmission rate. The proposed OSD-JSCC-P further supports progressive transmission across multiple rates and extends the framework to fading channels.

\begin{figure*}[!t]
    \centering
    \includegraphics[width=0.95\textwidth,trim=33 18 33 18,clip]{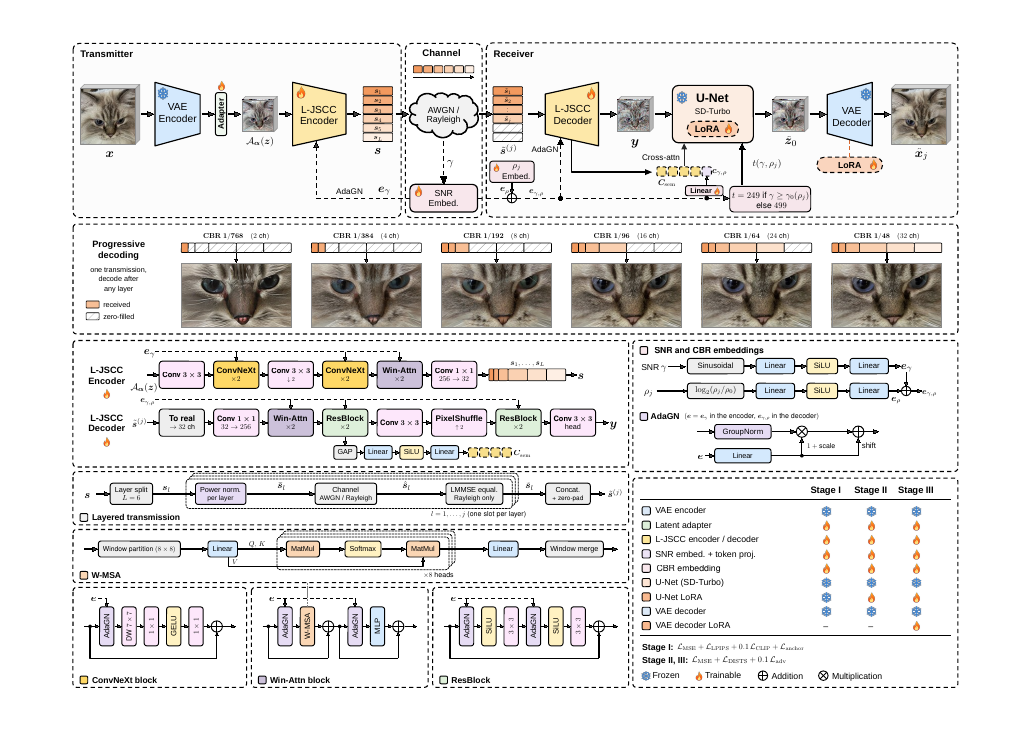}
    \caption{Overview of the proposed OSD-JSCC-P, including the transceiver, the SNR-conditioned codec, the progressive transmission and the three-stage training strategy.}
    \label{fig:osd_jscc_architecture}
\end{figure*}
\section{System Model}
\label{sec:system}

We consider a wireless image transmission system, where a transmitter sends an RGB image $\bm{x}\in\mathbb{R}^{3\times H\times W}$ to a receiver over a noisy channel. Here, $H$ and $W$ denote the image height and width, respectively, and $N=3HW$ denotes the source dimension. Unlike conventional JSCC systems with fixed-length codewords, the transmitter encodes $\bm{x}$ only once into a layered codeword $\bm{s}=[\bm{s}_1;\dots;\bm{s}_L]$, where the $l$-th layer $\bm{s}_l\in\mathbb{C}^{m_l}$ contains $m_l$ complex symbols. The layers are transmitted sequentially, and transmission can stop after any layer. Let $j\in\{1,\dots,L\}$ denote the number of the prefix layers have been transmitted for reconstruction. Transmitting these prefix layers requires $k_j=\sum_{l=1}^{j}m_l$ channel uses, yielding a CBR of
\begin{equation}
\rho_j=\frac{k_j}{N}.
\label{eq:cbr}
\end{equation}
To satisfy the average power constraint for every transmitted prefix, each layer is normalized independently as
\begin{equation}
\bar{\bm{s}}_l=\sqrt{m_l}\,\frac{\bm{s}_l}{\|\bm{s}_l\|_2},
\label{eq:power_constraint}
\end{equation}
which ensures unit average symbol power within each layer, i.e., $\|\bar{\bm{s}}_l\|_2^2/m_l=1$, and hence for any transmitted prefix, regardless of the stopping point. Normalizing the whole prefix instead would make the scaling of early layers depend on the total number of transmitted layers, so a prefix of a longer transmission would differ from the corresponding standalone short transmission.

The $l$-th layer is transmitted over the wireless channel, and the received signal is expressed as
\begin{equation}
\hat{\bm{s}}_l=h_l\,\bar{\bm{s}}_l+\bm{n}_l,
\label{eq:channel}
\end{equation}
where $h_l$ denotes the channel coefficient and $\bm{n}_l\sim\mathcal{CN}(\bm{0},\sigma^2\bm{I})$ denotes the additive white Gaussian noise. We consider both AWGN and block Rayleigh fading channels. For the AWGN channel, $h_l=1$, and we set $\tilde{\bm{s}}_l=\hat{\bm{s}}_l$. For the block Rayleigh fading channel, $h_l\sim\mathcal{CN}(0,1)$ remains constant within each layer and is drawn independently across layers, corresponding to layers transmitted in different coherence blocks. Under both channel models, the average SNR is given by $\gamma=10\log_{10}(1/\sigma^2)$ in dB. For the fading channel, the receiver is assumed to know $h_l$ and applies the LMMSE equalizer  to obtain
\begin{equation}
\tilde{\bm{s}}_l=\frac{h_l^{*}}{|h_l|^2+\sigma^2}\,\hat{\bm{s}}_l.
\label{eq:lmmse}
\end{equation}
Moreover, we assume that the average SNR $\gamma$ is available at both the transmitter and the receiver \footnote{The effect of imperfect SNR estimation and over-the-air performance are investigated in Section~\ref{sec:experiments}.}.

For a transmission prefix of length $j$, the receiver zero-pads the remaining $L-j$ layers to form the observation $\tilde{\bm{s}}^{(j)}=[\tilde{\bm{s}}_1;\dots;\tilde{\bm{s}}_j;\bm{0};\dots;\bm{0}]$, from which it reconstructs the image as $\hat{\bm{x}}_j$. For each considered channel model, we aim to optimize a single transmitter--receiver pair across all $L$ prefixes and the considered SNR range. To this end, we formulate the following optimization problem, given by
\begin{equation}
\min_{\bm{\Theta}}\;\mathbb{E}_{\bm{x},\gamma,j,\bm{h},\bm{n}}\bigl[\mathcal{L}(\bm{x},\hat{\bm{x}}_j)\bigr],
\label{eq:objective}
\end{equation}
where $\bm{\Theta}$ denotes the trainable parameters shared across prefixes and SNRs within each channel model, and $\mathcal{L}(\cdot,\cdot)$ accounts for both reconstruction distortion and perceptual quality. Our goal is to design a transceiver that minimizes~\eqref{eq:objective} while supporting progressive transmission with a single encoding pass and low-latency reconstruction at each prefix.

\section{Proposed OSD-JSCC-P}
\label{sec:method}

In this section, we present the proposed OSD-JSCC-P, as illustrated in \autoref{fig:osd_jscc_architecture}. We first give an overview of the framework, and then detail the SNR-conditioned latent JSCC, the progressive transmission, the receiver-side rate conditioning and the one-step diffusion interface. Finally, we describe the training strategy.

\subsection{Overview}

As shown in \autoref{fig:osd_jscc_architecture}, OSD-JSCC-P builds a latent JSCC codec around the pretrained VAE and one-step U-Net of SD-Turbo~\cite{rombach2022high,sauer2024adversarial}. At the transmitter, the VAE encoder $\mathcal{E}_{\mathrm{VAE}}$ first maps the image to a compact latent $\bm{z}=\mathcal{E}_{\mathrm{VAE}}(\bm{x})$. A latent adapter $\mathcal{A}_{\bm{\alpha}}$ then adapts $\bm{z}$ for channel transmission, and the JSCC encoder $\mathcal{E}_{\bm{\theta}}$ maps the result to the codeword
\begin{equation}
    \bm{s}=\mathcal{E}_{\bm{\theta}}\bigl(\mathcal{A}_{\bm{\alpha}}(\bm{z}),\gamma\bigr).
    \label{eq:pipeline_enc}
\end{equation}
The codeword $\bm{s}$ is organized into $L$ layers. Since~\eqref{eq:pipeline_enc} does not depend on how many layers are sent, the transmitter can set the CBR simply by sending the first $j$ layers.

At the receiver, the JSCC decoder $\mathcal{D}_{\bm{\phi}}$ maps the zero-padded observation of these layers, $\tilde{\bm{s}}^{(j)}$, to a latent estimate $\bm{y}$ and a set of conditioning tokens $\bm{C}$, i.e., $(\bm{y},\bm{C})=\mathcal{D}_{\bm{\phi}}(\tilde{\bm{s}}^{(j)},\gamma,\rho_j)$, where $\rho_j$ is the CBR in~\eqref{eq:cbr}. The U-Net $\mathcal{G}_{\bm{\psi}}$ then refines $\bm{y}$ with a single evaluation at timestep $t(\gamma,\rho_j)$, i.e.,
\begin{equation}
    \hat{\bm{z}}_0=\mathcal{G}_{\bm{\psi}}\bigl(\bm{y},\bm{C},t(\gamma,\rho_j)\bigr),
    \label{eq:pipeline_ref}
\end{equation}
and the VAE decoder outputs $\hat{\bm{x}}_j=\mathcal{D}_{\mathrm{VAE}}(\hat{\bm{z}}_0)$. Because every prefix of $\bm{s}$ is decodable, the receiver can also decode after each received layer, which yields progressively refined reconstructions $\hat{\bm{x}}_1,\dots,\hat{\bm{x}}_L$ from a single transmission.

To solve~\eqref{eq:objective}, OSD-JSCC-P uses one-step diffusion for low-latency reconstruction and supports multiple CBRs through the layer prefixes of one codeword. The reliability of the received signal varies with the SNR $\gamma$ and the received CBR $\rho_j$. The JSCC encoder is conditioned only on $\gamma$. At the receiver, both $\gamma$ and $\rho_j$ condition the JSCC decoder and determine the diffusion timestep. The following subsections detail each design.

\subsection{SNR-Conditioned Latent JSCC}

Instead of transmitting pixels, OSD-JSCC-P performs JSCC in the latent space of the pretrained VAE, where the image is represented by $\bm{z}\in\mathbb{R}^{4\times H/8\times W/8}$. The reason is two-fold. On the one hand, this is the space in which the diffusion prior operates, since the U-Net of SD-Turbo is trained to denoise the latents of this VAE. By transmitting $\bm{z}$, the receiver can pass its estimate to the U-Net without an additional mapping and thus preserves the generative prior of the pretrained model. On the other hand, $\bm{z}$ is 48 times smaller than the image, so the codec operates on a compact representation. Moreover, recent training-free TF-DJSCC~\cite{shunpu2025enabling} has shown that the features extracted by the pretrained VAE encoder, without any training, retain the perceptually relevant content and support a high-quality reconstruction of the image. These properties make the pretrained VAE latent a suitable starting point for latent JSCC. To further adapt this representation to transmission over a noisy channel, we introduce a residual adapter, given by
\begin{equation}
    \mathcal{A}_{\bm{\alpha}}(\bm{z})=\bm{z}+\mathcal{R}_{\bm{\alpha}}(\bm{z}),
    \label{eq:adapter}
\end{equation}
where the output layer of $\mathcal{R}_{\bm{\alpha}}$ is zero-initialized~\cite{zhang2025stablecodec}, such that training starts from the pretrained representation and departs from it only as far as the transmission benefits.

The JSCC encoder $\mathcal{E}_{\bm{\theta}}$ then maps the adapted latent to the codeword $\bm{s}$, and the JSCC decoder $\mathcal{D}_{\bm{\phi}}$ extracts a receiver feature $\bm{F}_r$ from the noisy observation. As shown in \autoref{fig:osd_jscc_architecture}, both of them combine convolutional blocks~\cite{liu2022convnet} at the latent resolution, which capture local structures, with window attention~\cite{liu2021swin} at a downsampled bottleneck, which captures long-range dependencies at a low cost. The SNR of a wireless link changes over time, and different SNRs call for different transmission strategies. At a low SNR, the codec should prioritize the coarse structures of the image to withstand strong noise, whereas at a high SNR it can afford to convey finer details. Training a separate model for each SNR allows such specialization but requires storing and switching among many models. Alternatively, a single model can be trained over a range of SNRs, but without explicit SNR information it must apply the same encoding and decoding mappings under all channel conditions, which compromises its performance. In ADJSCC~\cite{xu2022wireless}, attention modules provide explicit SNR modulation at block outputs. We incorporate SNR-conditioned normalization within the blocks of the encoder and decoder. Specifically, the SNR $\gamma$ is embedded as $\bm{e}_{\gamma}$ by sinusoidal features and a two-layer multilayer perceptron (MLP), and the group normalization (GN)~\cite{wu2018group} in every block of the encoder and decoder is replaced by adaptive group normalization (AdaGN)~\cite{dhariwal2021diffusion}, given by
\begin{equation}
    \operatorname{AdaGN}_{i}(\bm{F},\bm{e})=
    \operatorname{GN}(\bm{F})\odot\bigl(1+\bm{a}_{i}(\bm{e})\bigr)
    +\bm{b}_{i}(\bm{e}),
    \label{eq:adagn}
\end{equation}
where $\bm{F}$ denotes the feature tensor being normalized in the $i$-th block, $\bm{e}$ is its conditioning embedding, $\odot$ denotes the channel-wise product, and $\bm{a}_i(\cdot)$ and $\bm{b}_i(\cdot)$ project $\bm{e}$ to the scale and shift of that block. As a form of feature-wise linear modulation~\cite{perez2018film}, AdaGN only rescales and shifts the features according to the SNR, so all convolution and attention weights are shared across SNRs at a negligible computational overhead.
\subsection{Progressive Transmission}
\label{sec:layers}

The bandwidth available to a wireless link changes with scheduling, so the codec has to operate at multiple CBRs. The rate-adaptive variant of SwinJSCC~\cite{yang2024swinjscc} generates a rate-specific codeword by conditioning the encoder on the target CBR. OSD-JSCC-P generates a shared layered codeword whose layer prefixes correspond to the supported CBRs. Specifically, before conversion to complex symbols, the encoder produces a real-valued feature map $\bm{S}\in\mathbb{R}^{C_{\max}\times H'\times W'}$ with $C_{\max}$ channels at a downsampled resolution $H'\times W'$, which is split along the channel dimension into $L$ contiguous layers $\bm{S}=[\bm{S}_1;\dots;\bm{S}_L]$, where $\bm{S}_l\in\mathbb{R}^{c_l\times H'\times W'}$. Since each layer spans all spatial positions, even the first layer describes the whole image and supports a complete reconstruction. Every two real values of $\bm{S}_l$ form one complex symbol of $\bm{s}_l$, so the $l$-th layer occupies $m_l=c_lH'W'/2$ channel uses and is then normalized by~\eqref{eq:power_constraint}. Substituting $m_l$ into~\eqref{eq:cbr} gives $\rho_j=\frac{H'W'}{2N}\sum_{l=1}^{j}c_l$, i.e., the CBR is proportional to the number of transmitted feature channels. We let this number double from layer to layer at low CBRs, where each additional channel improves the reconstruction most, and grow linearly at high CBRs, where the quality approaches the limit of the VAE and finer steps suffice.

At the receiver, the number of received layers varies, so the decoder has to accept observations of different lengths. Equipping the decoder with a separate input layer for each prefix length would multiply the parameters and prevent the prefixes from sharing what they learn. Instead, the receiver separates the real and imaginary parts of each complex symbol in $\tilde{\bm{s}}_l$ and reshapes them into a real-valued tensor $\tilde{\bm{S}}_l\in\mathbb{R}^{c_l\times H'\times W'}$. Zero-padding the unreceived layers gives $\tilde{\bm{S}}^{(j)}=[\tilde{\bm{S}}_1;\dots;\tilde{\bm{S}}_j;\bm{0};\dots;\bm{0}]\in\mathbb{R}^{C_{\max}\times H'\times W'}$, which is the tensor representation of $\tilde{\bm{s}}^{(j)}$ supplied to the JSCC decoder. A shared $1\times1$ convolution first projects this tensor at each spatial position as
\begin{equation}
    \bm{W}\tilde{\bm{S}}^{(j)}=\sum_{l=1}^{j}\bm{W}_l\tilde{\bm{S}}_l,
    \label{eq:zero_fill}
\end{equation}
where $\bm{W}=[\bm{W}_1,\dots,\bm{W}_L]$ denotes the weights of the decoder's input projection, partitioned according to the transmitted layers. As shown in~\eqref{eq:zero_fill}, the missing layers contribute nothing to the output, and each received layer is projected by its own weights, which are shared by all prefixes that contain it. Hence, a single network decodes all $L$ prefixes.
To make the reconstruction improve with every received layer, the prefix length is randomly sampled during training, as described in Section~\ref{sec:training}.

\subsection{Receiver-Side Rate Conditioning}
\label{sec:rate_condition}

Similar to the SNR, the prefix length also changes the decoding task of the latent JSCC. From a short prefix, the decoder receives only the coarse content and has to infer the missing details, whereas from a long prefix it can rely on the received details. Without explicit rate information, the decoder must apply the same mapping to all prefixes, which compromises its performance. Therefore, we condition the decoder on the CBR $\rho_j$ in the same way as on the SNR \footnote{The rate is provided to the receiver only. Conditioning the encoder on the rate would make the first $j$ layers depend on where the transmission stops, so a prefix of a long transmission would differ from a standalone short transmission. Since the receiver knows $j$ from the number of received layers, it obtains $\rho_j$ without any side information.}. Specifically, $\rho_j$ is embedded as
\begin{equation}
    \bm{e}_{\rho}=g_{\bm{\beta}}\bigl(\log_2(\rho_j/\rho_0)\bigr),
    \label{eq:rate_embedding}
\end{equation}
where $\rho_0=1/96$ is the CBR of the single-rate OSD-JSCC \cite{tang2026osdjscc}, and $g_{\bm{\beta}}(\cdot)$ is a two-layer MLP with a zero-initialized output layer. Every AdaGN block of the decoder in~\eqref{eq:adagn} is then conditioned on
\begin{equation}
    \bm{e}_{\gamma,\rho}=\bm{e}_{\gamma}+\bm{e}_{\rho},
    \label{eq:receiver_condition}
\end{equation}
which jointly describes the channel quality and the amount of received information. Under this condition, the convolution and attention blocks of $\mathcal{D}_{\bm{\phi}}$ process the projected tensor $\bm{W}\tilde{\bm{S}}^{(j)}$ in~\eqref{eq:zero_fill} to obtain the receiver feature $\bm{F}_r$, while their weights remain shared across rates. This feature feeds the latent and semantic-token heads described next.

\subsection{One-Step Diffusion}
\label{sec:interface}

The latent recovered by the JSCC decoder contains residual distortion from channel noise and incomplete reception of the codeword. To improve perceptual quality with low decoding latency, the proposed framework refines this latent using the pretrained SD-Turbo U-Net in a single step, as in~\eqref{eq:pipeline_ref}. This requires three inputs: a latent to be refined, a cross-attention context to guide the reconstruction, and a timestep to control the refinement strength.

\subsubsection{One-Step Latent Refinement}
The key idea is to treat the recovered latent as an intermediate diffusion state and use the pretrained denoising prior to correct its residual distortion. Specifically, given a clean latent $\bm{z}_0$, the diffusion state at timestep $t$ is given by
\begin{equation}
    \bm{z}_t=\bm{z}_0+\sigma_t\bm{\epsilon},\qquad
    \bm{\epsilon}\sim\mathcal{N}(\bm{0},\bm{I}),
    \label{eq:forward}
\end{equation}
where $\sigma_t$ denotes the noise level. Following ~\cite{karras2022elucidating}, we employ a one-step Euler sampler to reconstruct the clean latent from the noisy diffusion state, given by
\begin{equation}
    \hat{\bm{z}}_0=\bm{z}_t-\sigma_t\,
    \epsilon_{\bm{\psi}}\!\left(\bm{z}_t/\sqrt{1+\sigma_t^{2}},\,t,\,\bm{C}\right),
    \label{eq:euler}
\end{equation}
where $\epsilon_{\bm{\psi}}$ denotes the U-Net with trainable parameters $\bm{\psi}$, and $\bm{C}$ is its cross-attention context. The diffusion backbone is initialized from SD-Turbo, which enables high-quality single-step generation through adversarial diffusion distillation~\cite{sauer2024adversarial}.

In OSD-JSCC-P, we set $\bm{z}_t=\bm{y}$, where $\bm{y}$ is produced by the JSCC decoder, and select $t$ according to the SNR and the received CBR. In this way, the receiver uses the generative prior to refine the recovered latent with only one U-Net evaluation. We next describe how the receiver constructs $\bm{y}$, $\bm{C}$ and $t$.

\subsubsection{Deterministic Latent Construction}
Given the conditioned receiver feature $\bm{F}_r$, the latent head of the JSCC decoder constructs the diffusion input through a deterministic mapping, given by
\begin{equation}
    \bm{y}=\mathcal{H}_{\mu}(\bm{F}_r),
    \label{eq:state}
\end{equation}
where $\mathcal{H}_{\mu}(\cdot)$ denotes the mean head within $\mathcal{D}_{\bm{\phi}}$, which upsamples $\bm{F}_r$ to produce $\bm{y}\in\mathbb{R}^{4\times H/8\times W/8}$ at the VAE resolution.

We directly feed the mean head's output $\bm{y}$ in~\eqref{eq:state} to the U-Net. Compared with our preliminary work~\cite{tang2026osdjscc}, we remove the variance head and stochastic sampling. This is because the training objective does not encourage a nonzero variance, and the predicted variance collapses during training.
\subsubsection{Semantic and Reliability Conditioning}
The cross-attention context guides the U-Net using both the received image content and its reliability. Although SD-Turbo uses text guidance, transmitting image-specific captions requires additional channel uses. Moreover, the studies in \cite{shunpu2025enabling,zhang2025stablecodec} report limited reconstruction gains from transmitted captions. Motivated by these observations, OSD-JSCC-P constructs the context directly from the received signal and the receiver condition, without transmitting captions. Specifically, global pooling and an MLP map the same receiver feature $\bm{F}_r$ to $K$ semantic tokens $\bm{C}_{\mathrm{sem}}$, which summarize the image content. Moreover, the combined condition $\bm{e}_{\gamma,\rho}$ is projected to a reliability token $\bm{c}_{\gamma,\rho}$, which informs the U-Net of the channel quality and the amount of received information. The cross-attention context is then given by
\begin{equation}
    \bm{C}=[\bm{C}_{\mathrm{sem}};\bm{c}_{\gamma,\rho}].
    \label{eq:tokens}
\end{equation}
For one attention head, linear projections give $\bm{Q}=\bm{U}\bm{W}_{Q}$, $\bm{K}=\bm{C}\bm{W}_{K}$ and $\bm{V}=\bm{C}\bm{W}_{V}$, where $\bm{U}$ denotes the U-Net feature sequence. The cross-attention output is~\cite{rombach2022high}
\begin{equation}
    \operatorname{Attn}(\bm{U},\bm{C})=
    \operatorname{softmax}\!\left(\frac{\bm{Q}\bm{K}^{\mathsf{T}}}{\sqrt{d}}\right)\bm{V},
    \label{eq:cross_attention}
\end{equation}
where $d$ is the head dimension and softmax operates over the context tokens. This provides semantic and reliability guidance without additional channel uses.

\subsubsection{Rate- and SNR-Adaptive Timestep Selection}
The timestep controls the refinement strength and should match the residual distortion of $\bm{y}$. A small timestep helps preserve the received structure, whereas a large timestep provides stronger denoising at the risk of altering reliable content. Since the reliability of $\bm{y}$ depends on both channel quality and prefix length, we select the timestep jointly according to the SNR $\gamma$ and the CBR $\rho_j$. Specifically, SD-Turbo is distilled to denoise from a few discrete timesteps of its trailing schedule~\cite{sauer2024adversarial}, so we select between two of them instead of interpolating between them. The selection uses a rate-dependent SNR threshold, given by
\begin{equation}
    t(\gamma,\rho_j)=
    \begin{cases}
        249, & \gamma\geq\gamma_{0}(\rho_j),\\
        499, & \gamma<\gamma_{0}(\rho_j),
    \end{cases}
    \label{eq:routing}
\end{equation}
where $\gamma_0(\rho_j)$ is selected separately for each rate. Thus, the receiver applies stronger refinement below the threshold and milder refinement at or above it, while accounting for the amount of received information through the rate-dependent threshold. Finally, substituting the deterministic latent $\bm{z}_t=\bm{y}$, the context $\bm{C}$ in~\eqref{eq:tokens}, and the selected timestep into~\eqref{eq:euler} yields $\hat{\bm{z}}_0$. The VAE decoder then reconstructs $\hat{\bm{x}}_j=\mathcal{D}_{\mathrm{VAE}}(\hat{\bm{z}}_0)$, completing the one-step refinement in~\eqref{eq:pipeline_ref}.

\subsection{Training Strategy}
\label{sec:training}

We first train a single-rate OSD-JSCC model at $\rho_0$ following our preliminary work~\cite{tang2026osdjscc}. We then use its weights to initialize OSD-JSCC-P and fine-tune it across all rates, followed by adaptation to Rayleigh fading.

\subsubsection{Single-Rate Training}
Following StableCodec~\cite{zhang2025stablecodec}, we train the single-rate model in three stages over AWGN, with the SNR sampled uniformly from $[0,20]$~dB. The VAE encoder remains frozen throughout training. In Stages~I and~II, we train the latent adapter, JSCC codec, SNR embeddings and token projections, together with the U-Net parameters $\bm{\psi}$, which include LoRA~\cite{hu2022lora} and the input and output convolutions. The remaining U-Net weights and the VAE decoder are frozen. Stage~I learns to reconstruct the image using
\begin{equation}
\mathcal{L}_{\mathrm{S1}} = \mathcal{L}_{\mathrm{MSE}} +
\mathcal{L}_{\mathrm{LPIPS}} +
\lambda_{\mathrm{CLIP}}\mathcal{L}_{\mathrm{CLIP}},
\label{eq:stage1_loss}
\end{equation}
where the three loss terms are pixel MSE, LPIPS~\cite{zhang2018lpips} and CLIP~\cite{radford2021clip}, respectively, and $\lambda_{\mathrm{CLIP}}>0$ weights the CLIP loss.

Once reconstruction stabilizes in Stage~I, we introduce adversarial training in Stage~II to improve the perceptual quality of the reconstructed images. The Stage~II training objective is
\begin{equation}
\mathcal{L}_{\mathrm{S2}} = \mathcal{L}_{\mathrm{MSE}} +
\mathcal{L}_{\mathrm{DISTS}} +
\lambda_{\mathrm{adv}}\mathcal{L}_{\mathrm{adv}},
\label{eq:stage2_loss}
\end{equation}
where $\mathcal{L}_{\mathrm{DISTS}}$ is the DISTS loss~\cite{ding2022dists} and $\mathcal{L}_{\mathrm{adv}}$ is the adversarial loss weighted by $\lambda_{\mathrm{adv}}>0$. The discriminator uses trainable heads on a frozen DINOv3 backbone~\cite{simeoni2025dinov3}.

Finally, Stage~III trains only the VAE decoder's convolutional LoRA using $\mathcal{L}_{\mathrm{S2}}$, while keeping the preceding modules frozen. The LoRA weights are merged after training with no additional inference cost.

\subsubsection{Initialization of OSD-JSCC-P}
We expand the trained single-rate model to initialize OSD-JSCC-P. The encoder output layer and decoder input layer inherit the weights corresponding to the original codeword. The additional encoder output channels use small random weights to receive distinct gradients, whereas the decoder weights for the new input channels start from zero. Together with the zero-initialized rate embedding in~\eqref{eq:rate_embedding}, this initialization reproduces the single-rate receiver exactly at $\rho_j=\rho_0$.

\subsubsection{Multi-Rate Fine-Tuning}
We repeat the three-stage training for OSD-JSCC-P with the same SNR sampling and a uniformly sampled prefix length $j\in\{1,\dots,L\}$ per micro-batch to optimize~\eqref{eq:objective}. Differently, Stage~I trains the expanded codec and rate embedding while keeping the U-Net and VAE decoder frozen. To preserve the pretrained model's reconstruction performance at $\rho_0$, we add a latent anchor loss to~\eqref{eq:stage1_loss}, given by
\begin{equation}
\begin{aligned}
\mathcal{L}_{\mathrm{S1}}^{\mathrm{P}} &= \mathcal{L}_{\mathrm{S1}} + \lambda_{\mathrm{a}}\mathcal{L}_{\mathrm{anchor}}, \\
\end{aligned}
\label{eq:progressive_stage1_loss}
\end{equation}
where
\begin{equation}
  \mathcal{L}_{\mathrm{anchor}} = \mathbb{I}[\rho_j=\rho_0]\,\bigl\|\bm{y}-\bm{y}^{\mathrm{ref}}\bigr\|_2^2,
\end{equation}
and $\lambda_{\mathrm{a}}>0$ is a hyperparameter, $\mathbb{I}[\cdot]$ is the indicator function, and $\bm{y}^{\mathrm{ref}}$ is the output of the frozen single-rate codec under the same input and noise realization. After this stage, we select $\gamma_0(\rho_j)$ using validation crops for timestep selection through~\eqref{eq:routing} in the subsequent stages and during inference.

In Stage~II, we unfreeze the U-Net's LoRA parameters and its input and output convolutional layers. We train these components jointly with the JSCC codec across all rates using the loss in~\eqref{eq:stage2_loss}.
In Stage~III, we retain the same loss and fine-tune the VAE decoder using LoRA. The VAE decoder is shared across rates and receives no explicit rate information. We find that tuning this decoder alone improves reconstruction at low rates but degrades it at high rates. We therefore continue to update the parameters trained in Stage~II at a reduced learning rate, allowing the rate-conditioned modules to compensate for changes in the shared decoder.
Finally, we adapt a copy of the AWGN-trained model to block Rayleigh fading using the Stage~III fine-tuning procedure.

\begin{figure}[!t]
\centering
\subfloat[Experiment layout]{\includegraphics[width=0.49\columnwidth]{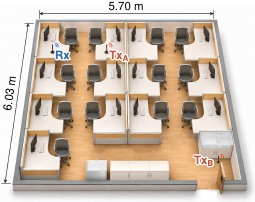}\label{fig:ota_layout}}\hfill
\subfloat[Hardware]{\includegraphics[width=0.49\columnwidth]{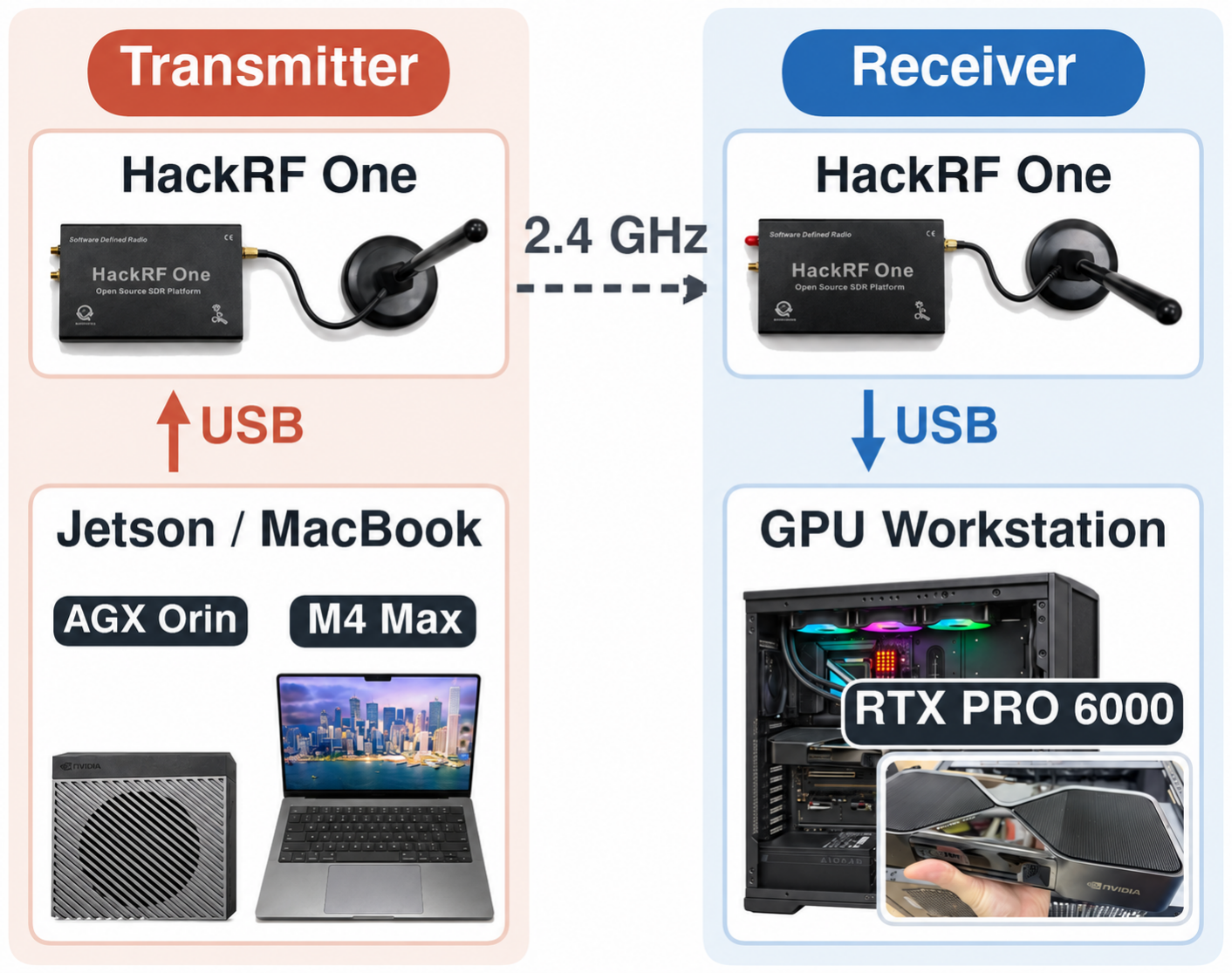}\label{fig:ota_hardware}}
\caption{Layout and hardware of the over-the-air prototype.}
\label{fig:ota_setup}
\end{figure}

\section{Real-World Deployment}
\label{sec:deployment}

In this section, we present the OSD-JSCC-P prototype and describe how we accelerate the VAE encoder at the transmitter and the U-Net and VAE decoder at the receiver. We then describe the radio-frequency (RF) pipeline used for over-the-air transmission.

\subsection{System Architecture}

\begin{table}[!t]
\centering
\tablelayout
\caption{Configuration of the over-the-air prototype.}
\label{tab:ota}
\begin{tabular*}{\columnwidth}{@{\extracolsep{\fill}}ll@{}}
\toprule
\textbf{Parameter} & \textbf{Value} \\
\midrule
Transmitter & Jetson AGX Orin or MacBook Pro (M4 Max) \\
Receiver & Workstation with an RTX Pro 6000 \\
Radio & HackRF One \\
\tablegroupsep
Carrier frequency & 2.4~GHz \\
Bandwidth & 10~MHz \\
OFDM symbol & 64-point FFT, cyclic prefix of 16 \\
Subcarriers & 48 data, 4 pilot, 12 null \\
\tablegroupsep
Payload at CBR $1/96$ & 12{,}288 symbols in 8 packets \\
Retransmission & None or up to 8 times \\
\bottomrule
\end{tabular*}
\end{table}

\begin{figure}[!t]
\centering
\includegraphics[width=\columnwidth]{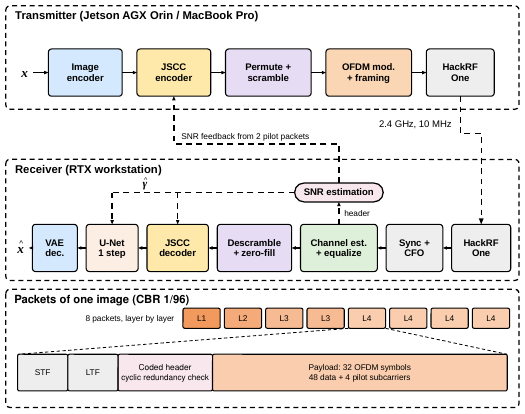}
\caption{Processing pipeline of the prototype and packet structure for the first four layers of a Kodak image.}
\label{fig:deploy_pipeline}
\end{figure}

As shown in \autoref{fig:ota_hardware}, the transmitter consists of an embedded device, i.e., an NVIDIA Jetson AGX Orin or a MacBook Pro with an Apple M4 Max, and a HackRF One software-defined radio, while the receiver consists of a second HackRF One\footnote{\url{https://github.com/greatscottgadgets/hackrf}} and a workstation with an NVIDIA RTX Pro 6000 GPU. The configuration is summarized in Table~\ref{tab:ota}, and the processing pipeline is illustrated in \autoref{fig:deploy_pipeline}. At the transmitter, the image is encoded into the layered codeword, which is modulated into OFDM packets and sent over a 10~MHz channel at 2.4~GHz. At the receiver, the packets are synchronized and equalized, and the recovered symbols are decoded by the JSCC decoder, the one-step U-Net and the VAE decoder.

\subsection{Inference Acceleration}

\begin{figure}[!t]
\centering
\includegraphics[width=\columnwidth]{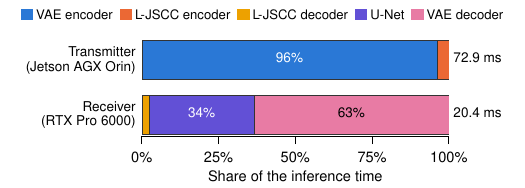}
\caption{Share of each network in the inference time of OSD-JSCC-P for a $768\times512$ image.}
\label{fig:latency_breakdown}
\end{figure}

To accelerate inference on the prototype, we export all networks in the full OSD-JSCC-P model as static graphs and run them with half precision (FP16) on the native inference framework of each device, i.e., TensorRT\footnote{\url{https://developer.nvidia.com/tensorrt}} on the Jetson and the RTX Pro 6000, and Core ML\footnote{\url{https://developer.apple.com/documentation/coreml}}/MLX\footnote{\url{https://opensource.apple.com/projects/mlx/}} on the MacBook. Compared with the PyTorch implementation, the absolute difference is less than 0.01~dB for PSNR and less than 0.001 for each of LPIPS and DISTS. However, as shown in \autoref{fig:latency_breakdown}, even with FP16 inference, the 34M-parameter VAE encoder accounts for 96\% of the inference time at the transmitter, and the VAE decoder accounts for 63\% of that at the receiver. To further reduce end-to-end latency, we develop a lightweight variant, denoted OSD-JSCC-P (tiny). Specifically, we replace the VAE encoder with the 1.2M-parameter TAESD encoder\footnote{\url{https://github.com/madebyollin/taesd}} and train it to reproduce the latent $\bm{z}$ produced by the original encoder. At the receiver, we retain the one-step U-Net in FP16 and progressively prune the VAE decoder, reducing its parameter count from 49.5M to 31.5M. We then jointly train the TAESD encoder and the pruned decoder by knowledge distillation from the full OSD-JSCC-P model. The supplementary material describes the pruning and distillation procedures and reports the reconstruction quality of the lightweight model. After training, the lightweight transmitter runs in FP16 with Core ML on the MacBook, while on the Jetson we further apply 8-bit integer (INT8) quantization in TensorRT.

\subsection{RF Pipeline}

\begin{figure}[!t]
\centering
\includegraphics[width=0.9\columnwidth]{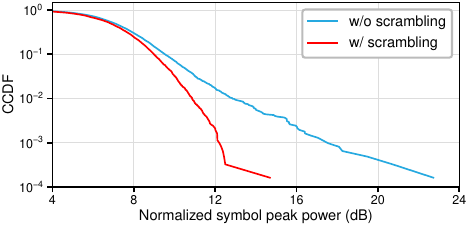}
\caption{CCDF of payload OFDM symbol peak power normalized by the average power of the complete transmitted waveform for each image, with and without scrambling, on Kodak at a CBR of $1/96$.}
\label{fig:papr}
\end{figure}

We transmit the JSCC layers in order using the OFDM packet format of DeepStream~\cite{chi2025deepstream}, allowing the receiver to reconstruct the image after each complete layer. As shown in \autoref{fig:deploy_pipeline}, the first four layers of a Kodak image occupy one, one, two and four packets, respectively. Each packet contains a short training field (STF), a long training field (LTF), a convolutionally coded header and 32 payload OFDM symbols. Within each payload symbol, we map 96 real-valued features onto 48 data subcarriers. Correlation among these features can cause the subcarrier signals to add coherently in the inverse FFT, yielding a high peak-to-average power ratio (PAPR). DeepStream reduces PAPR by optimizing a cross-subcarrier precoder and then fine-tuning its JSCC codec. To avoid this fine-tuning step, we limit transmit power back-off by permuting the OSD-JSCC-P symbols across data subcarriers and rotating their phases according to
\begin{equation}
X_n[k]=s_n[\pi(k)]\,e^{j\varphi_{n,k}},
\label{eq:scramble}
\end{equation}
where $s_n[k]$ and $X_n[k]$ denote the symbols before and after scrambling, respectively, on data subcarrier $k$ of OFDM symbol $n$. The permutation $\pi(\cdot)$ and pseudo-random phases $\varphi_{n,k}$ are fixed and known at both ends. Because the transmit gain is fixed per image, we divide each payload symbol's peak power by the average power of the full waveform. \autoref{fig:papr} compares the complementary cumulative distribution functions (CCDFs) of this ratio with and without scrambling across the 24 Kodak images. Scrambling lowers the 99.9th percentile from 17.26 to 12.11~dB and the observed maximum from 22.72 to 14.69~dB.

After carrier frequency offset correction, zero-forcing equalization and pilot-based phase tracking, the receiver inverts~\eqref{eq:scramble} to restore the feature order. To estimate the SNR for decoding, we re-encode the decoded header to obtain reference symbols $b_n[k]$. With unit average reference power, the mean squared error of the equalized header symbols $\tilde{b}_n[k]$ gives the squared error vector magnitude (EVM). The EVM-to-SNR relation~\cite{mahmoud2009evm} then gives the effective SNR in dB as
\begin{equation}
\hat{\gamma}=-10\log_{10}\Bigl(\operatorname*{median}_{n}\,\frac{1}{48}\sum_{k=1}^{48}\bigl|\tilde{b}_n[k]-b_n[k]\bigr|^2\Bigr),
\label{eq:snr_estimate}
\end{equation}
where we take the median over header OFDM symbols to reduce sensitivity to outliers~\cite{assimakopoulos2013evm}. Since the encoder needs the SNR before generating the codeword, we apply the same estimator to the headers of two pilot packets sent before each image transmission.

\section{Experiments}
\label{sec:experiments}

\subsection{Experimental Setup}

We train OSD-JSCC-P on 14{,}046 images from Flickr2K, DIV2K~\cite{agustsson2017ntire}, the CLIC2020 professional set, the CLIC2021 test set and LSDIR~\cite{li2023lsdir}. By transmitting successive prefixes of the codeword, one model supports six CBRs $\rho_j\in\{1/768,1/384,1/192,1/96,1/64,1/48\}$. During training over AWGN, we sample the prefix length uniformly for each mini-batch. We fine-tune a copy of this model for block Rayleigh fading.

We evaluate reconstruction fidelity and perceptual quality on 24 Kodak images\footnote{\url{https://r0k.us/graphics/kodak/}} and 428 CLIC2020 test images\footnote{\url{https://www.tensorflow.org/datasets/catalog/clic}}. We report PSNR and MS-SSIM~\cite{wang2003multiscale} for fidelity, and LPIPS~\cite{zhang2018lpips}, DISTS~\cite{ding2022dists}, PieAPP~\cite{prashnani2018pieapp} and FID~\cite{heusel2017gans} for perceptual quality. We compare OSD-JSCC-P with thirteen baselines in three groups.
\begin{itemize}
\item \textbf{Separation-based schemes.} We evaluate BPG, VTM and ELIC~\cite{he2022elic} alongside three generative image codecs. MS-ILLM~\cite{muckley2023improving} uses adversarial training, while PerCo~\cite{careil2024perco} and StableCodec~\cite{zhang2025stablecodec} reconstruct images using multi-step and one-step diffusion, respectively. For each codec, we select the source rate, 5G LDPC code rate and QAM order to fit the channel-use budget.
\item \textbf{Learned JSCC.} At each rate, we train the transformer-based SwinJSCC~\cite{yang2024swinjscc}, the state-space model MambaJSCC~\cite{wu2024mambajscc} and NTSCC~\cite{dai2022ntscc}, which allocates channel symbols according to image content.
\item \textbf{Generative JSCC.} We evaluate DiffJSCC~\cite{yang2024diffusion}, TF-DJSCC~\cite{shunpu2025enabling} and HiFi-DiffCom~\cite{wang2024diffcom}, which use diffusion priors for image reconstruction. We also include TokenCom~\cite{qiao2025tokencom}, which transmits token indices and predicts missing tokens at the receiver.
\end{itemize}
More detail on the experimental setup and implementation can be found in the supplementary material.

\subsection{Performance Evaluation}
\label{sec:performance}

\subsubsection{Performance Across SNRs}

\begin{figure*}[!t]
\centering
\includegraphics[width=\textwidth]{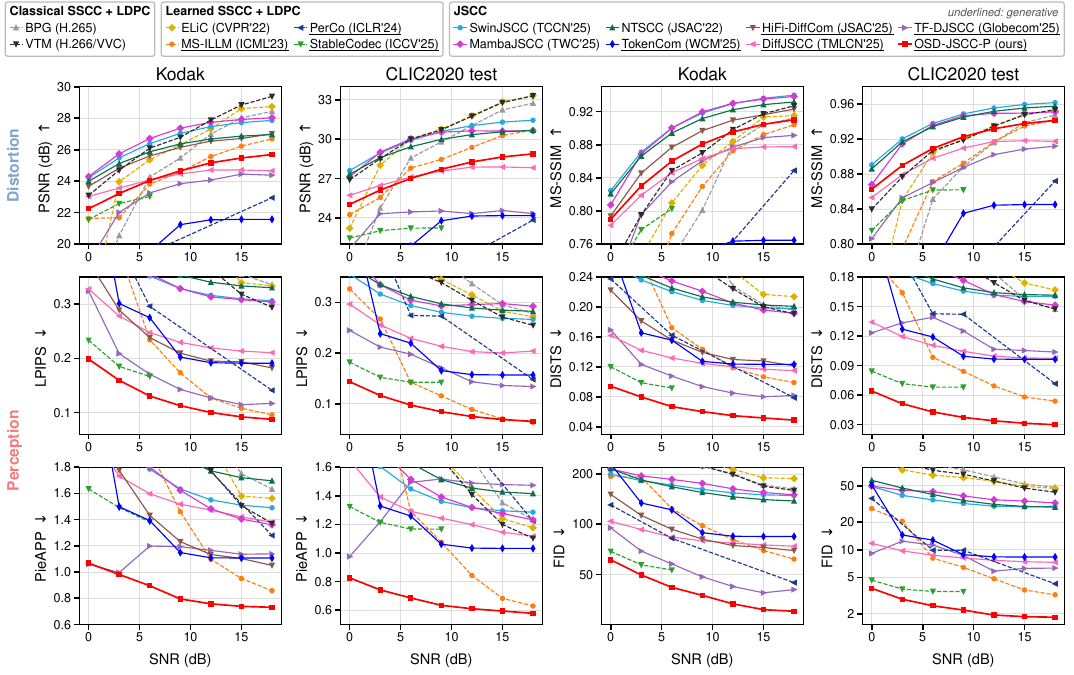}
\caption{Performance comparison on Kodak and CLIC2020 versus the SNR over the AWGN channel at a CBR of $1/96$.}
\label{fig:cr96_vs_snr}
\end{figure*}

\autoref{fig:cr96_vs_snr} compares OSD-JSCC-P with the baselines across SNRs over the AWGN channel. Using the first four layers of each codeword, OSD-JSCC-P achieves better perceptual quality than the baselines at nearly all tested SNRs on both datasets, as measured by LPIPS, DISTS and FID. Specifically, compared with the best diffusion-based JSCC baseline, OSD-JSCC-P reduces LPIPS by an average of 25\% on Kodak and 48\% on CLIC2020. The MSE-trained JSCC baselines generally achieve higher PSNR, but their reconstructions tend to lose fine details~\cite{blau2019rethinking}. At high SNRs, the PSNR of OSD-JSCC-P continues to improve, whereas that of TokenCom levels off on both datasets, consistent with the quantization imposed by its VQGAN codebook. OSD-JSCC-P also achieves PSNR comparable to that of DiffJSCC and higher than that of TF-DJSCC. These results demonstrate the advantage of refining the received latent in a single denoising step, which improves perceptual quality while preserving the structure of the transmitted image.

\subsubsection{Performance Across CBRs}

\begin{figure*}[!t]
\centering
\includegraphics[width=\textwidth]{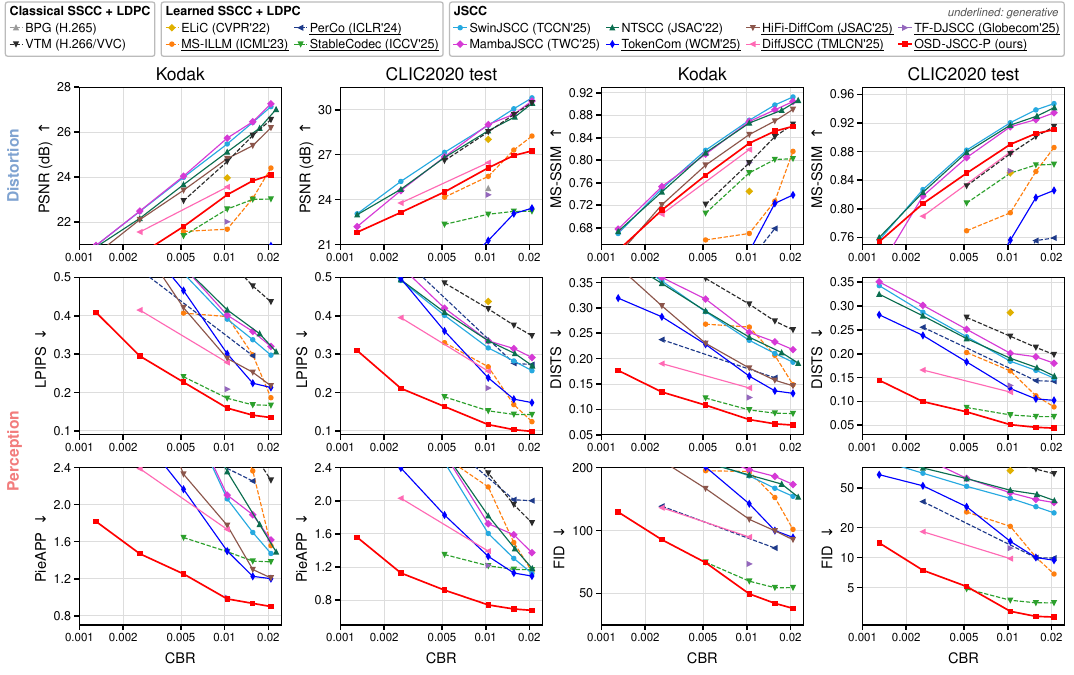}
\caption{Performance comparison of different methods on Kodak and CLIC2020 versus the CBR over the AWGN channel, where the SNR is 3~dB.}
\label{fig:vs_cr}
\end{figure*}

\autoref{fig:vs_cr} compares OSD-JSCC-P with the baselines across six CBRs at an SNR of 3~dB. For this comparison, OSD-JSCC-P decodes successive prefixes of the same transmission, and the three learned JSCC baselines use the models trained at each tested CBR. On both datasets, OSD-JSCC-P achieves better perceptual quality than the baselines at every tested CBR in terms of LPIPS, DISTS and PieAPP, and achieves the best FID at nearly every CBR. Its advantage is largest at the two lowest CBRs, $1/768$ and $1/384$, where the MSE-trained JSCC baselines produce blurred images. At these CBRs, the available channel uses cannot accommodate the bitstreams of the separation-based schemes, including StableCodec+LDPC, which uses the same SD-Turbo backbone as OSD-JSCC-P. At $\mathrm{CBR}=1/768$, OSD-JSCC-P uses its diffusion prior to reconstruct a recognizable image from just two feature channels. These results further demonstrate that a single OSD-JSCC-P model maintains its perceptual advantage across all six CBRs.
\begin{figure}[!t]
\centering
\includegraphics[width=\columnwidth]{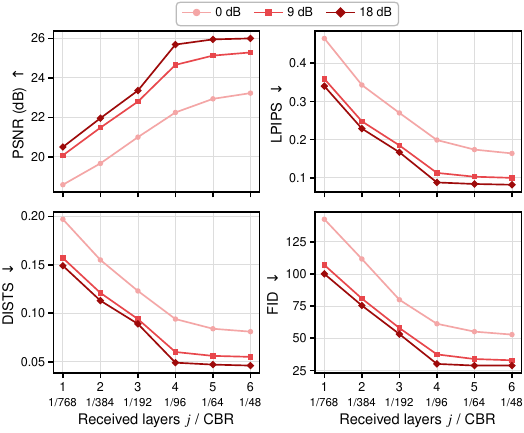}
\caption{Perceptual quality (LPIPS, DISTS and FID) and fidelity (PSNR) of OSD-JSCC-P on Kodak after decoding the first $j$ layers of one transmission over the AWGN channel at 0, 9 and 18~dB.}
\label{fig:progressive}
\end{figure}

As shown in \autoref{fig:progressive}, OSD-JSCC-P achieves better perceptual quality on Kodak as the receiver decodes more layers of the same transmission at each of the three tested SNRs. The first four layers provide most of the improvement. For example, at 18~dB, increasing the number of decoded layers from one to four reduces LPIPS from about 0.34 to 0.09, DISTS from 0.15 to 0.05 and FID from 100 to 30. With all six layers, the corresponding values are approximately 0.08, 0.05 and 29. These results demonstrate that OSD-JSCC-P supports progressive transmission, allowing the receiver to reconstruct the image from the first layer and improve its perceptual quality as more layers arrive.

\subsubsection{Cost of Rate Adaptivity}

\begin{figure}[!t]
\centering
\includegraphics[width=\columnwidth]{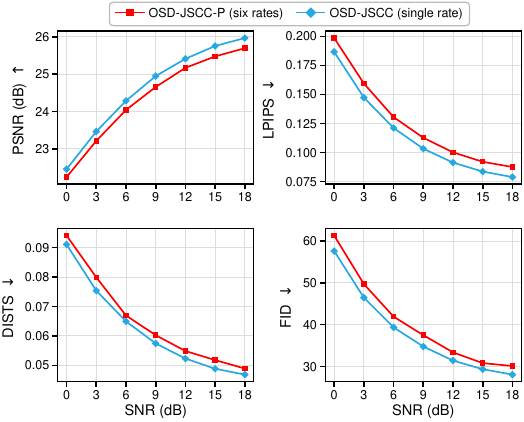}
\caption{Performance comparison of OSD-JSCC-P and the single-rate OSD-JSCC~\cite{tang2026osdjscc} on Kodak over the AWGN channel at a CBR of $1/96$.}
\label{fig:cost}
\end{figure}

\autoref{fig:cost} compares OSD-JSCC-P after decoding the first four layers with the single-rate OSD-JSCC trained at the same CBR. Across the tested SNRs on Kodak, the LPIPS of OSD-JSCC-P is only about 0.01 higher than that of the single-rate model. The gap is at most 0.005 in DISTS and less than four points in FID. The PSNR gap is below 0.3~dB on Kodak and below 0.5~dB on CLIC2020. These results demonstrate the effectiveness of the proposed progressive architecture and multi-rate training in supporting six CBRs with a single model.

\subsubsection{Robustness to SNR Estimation Errors}
\label{sec:snr_mismatch}

\begin{figure}[!t]
\centering
\includegraphics[width=\columnwidth]{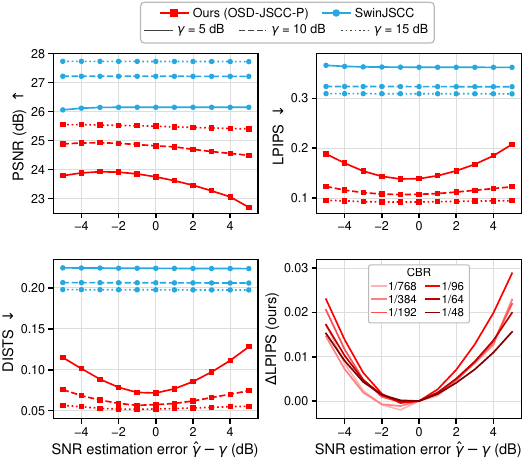}
\caption{Performance of OSD-JSCC-P and SwinJSCC on Kodak versus the SNR estimation error over the AWGN channel. The lower-right panel shows the LPIPS change of OSD-JSCC-P across all six CBRs.}
\label{fig:snr_mismatch}
\end{figure}

In \autoref{fig:snr_mismatch}, we compare OSD-JSCC-P and SwinJSCC on Kodak under SNR estimation errors. At each true SNR $\gamma\in\{5,10,15\}$~dB, we vary the estimate $\hat{\gamma}=\gamma+\Delta$ used by the codecs, with $\Delta\in[-5,5]$~dB. OSD-JSCC-P also uses this estimate to select the refinement timestep. SwinJSCC shows little change in reconstruction quality as the estimate varies. For OSD-JSCC-P, perceptual quality degrades gradually across all six CBRs, particularly when the SNR is overestimated. For the four-layer reconstruction, errors within 2~dB increase LPIPS and DISTS by less than 0.02 relative to their values with the true SNR. At a true SNR of 5~dB, using an estimate of 10~dB increases the LPIPS of OSD-JSCC-P from about 0.14 to 0.21, still well below the 0.36 of SwinJSCC with the true SNR. These results show that OSD-JSCC-P maintains its perceptual advantage over SwinJSCC even with SNR estimation errors of up to 5~dB, demonstrating the effectiveness of the proposed SNR conditioning approach.

\subsubsection{Rayleigh Fading Channel}

\begin{figure}[!t]
\centering
\includegraphics[width=\columnwidth]{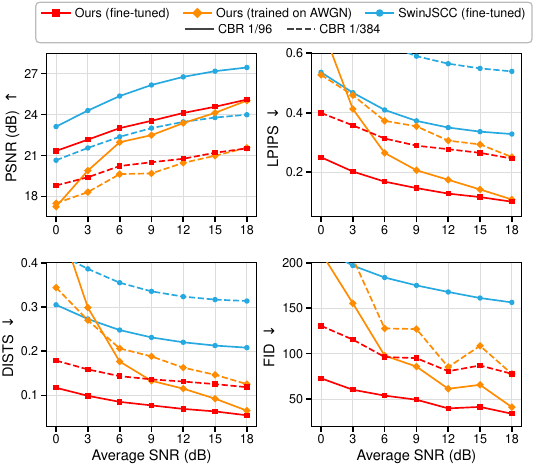}
\caption{Performance comparison on Kodak over the block Rayleigh fading channel with LMMSE equalization at CBRs of $1/384$ and $1/96$.}
\label{fig:rayleigh}
\end{figure}

In \autoref{fig:rayleigh}, we compare OSD-JSCC-P with fine-tuned SwinJSCC on Kodak under block Rayleigh fading. From this figure, we can see that OSD-JSCC-P achieves better perceptual quality after fine-tuning, particularly at low SNRs. For example, at an average SNR of 0~dB, fine-tuning reduces LPIPS from 0.70 to 0.25 for the four-layer reconstruction. At the same SNR, the AWGN-trained model gives worse perceptual quality with four layers than with two. Since the layers fade independently, features in the additional layers can remain unreliable after LMMSE equalization. The gain from fine-tuning decreases at higher SNRs and comes at some cost in perceptual quality over AWGN. For SwinJSCC, fine-tuning mainly improves PSNR. Across all 42 tested combinations of CBR and SNR, fine-tuned OSD-JSCC-P consistently outperforms fine-tuned SwinJSCC in LPIPS, DISTS and FID. These results demonstrate that, with fine-tuning, OSD-JSCC-P can improve perceptual quality as more layers are received under block Rayleigh fading.

\subsubsection{Visual Comparison}

\begin{figure*}[!t]
\centering
\includegraphics[width=\textwidth]{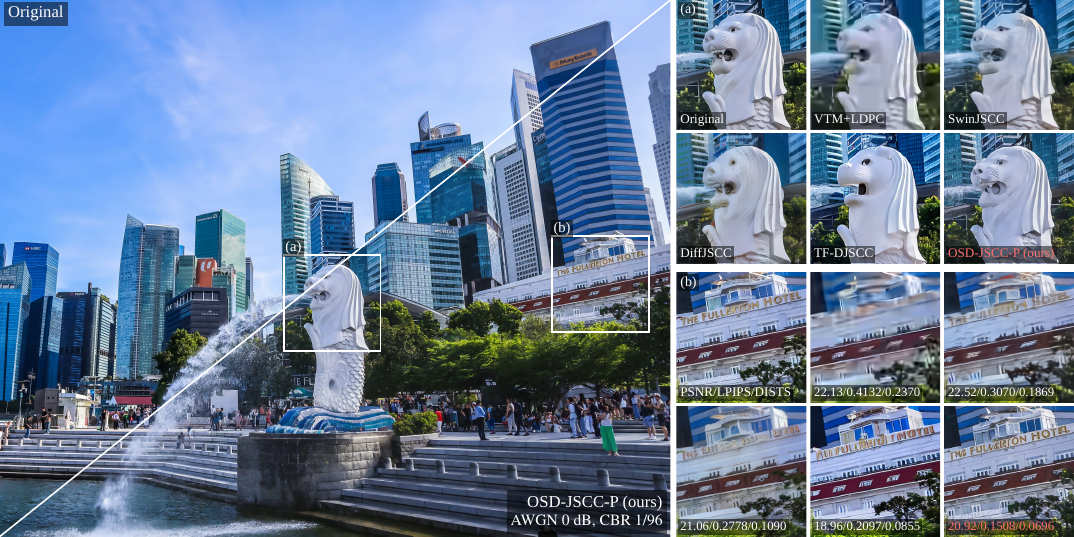}
\caption{Visual comparison over the AWGN channel at an SNR of 0~dB and a CBR of $1/96$.}
\label{fig:merlion_awgn_0db}
\end{figure*}

\begin{figure}[!t]
\centering
\includegraphics[width=\columnwidth]{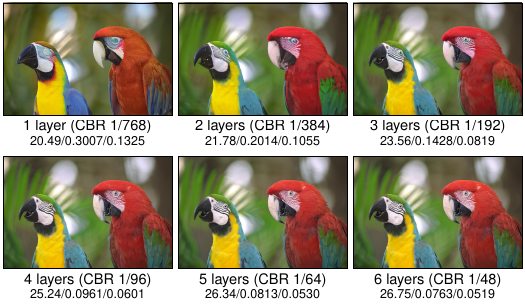}
\caption{Progressive decoding of OSD-JSCC-P over the AWGN channel at 3~dB, where each panel decodes the first $j$ layers of one transmission. Numbers denote PSNR (dB), LPIPS and DISTS in that order.}
\label{fig:progressive_vis}
\end{figure}

\autoref{fig:teaser}(a) and \autoref{fig:merlion_awgn_0db} show visual comparisons, with PSNR, LPIPS and DISTS computed on the full image. OSD-JSCC-P reconstructs clearer textures and sharper edges than the baselines, e.g., the fur of the cats and the Merlion, and keeps the hotel sign in \autoref{fig:merlion_awgn_0db}(b) legible, whereas the other methods blur or distort it. \autoref{fig:progressive_vis} further shows the reconstructions after each layer of one transmission. The first layer already conveys the layout of the scene, and the later layers correct the colors and add textures without changing the overall appearance, i.e., they refine rather than replace the earlier reconstruction.

\subsubsection{Latency}

\begin{table}[t]
\centering
\tablelayout
\caption{Per-image running times on Kodak at an SNR of 12~dB and a CBR of $1/96$ (OSD-JSCC-P is faster than the baseline in \tablegain{green} and slower in \tablecost{red}).}
\label{tab:latency}
\newcommand{\latencycell}[3]{#1\,{\scriptsize #2{(#3$\times$)}}}
\setlength{\tabcolsep}{2pt}
\begin{tabular*}{\columnwidth}{@{\extracolsep{\fill}}lrrr@{}}
\toprule
\textbf{Method} & \textbf{Encoding (s)} & \textbf{Decoding (s)} & \textbf{Total (s)} \\
\midrule
\multicolumn{4}{@{}l}{\textit{Classical image codec + channel coding}} \\
BPG+LDPC & \latencycell{0.0650}{\tablegain}{2.66} & \latencycell{0.0100}{\tablecost}{7.02} & \latencycell{0.0750}{\tablecost}{1.26} \\
VTM+LDPC & \latencycell{8.0868}{\tablegain}{331} & \latencycell{0.0642}{\tablecost}{1.09} & \latencycell{8.1510}{\tablegain}{86.17} \\
\tablegroupsep
\multicolumn{4}{@{}l}{\textit{Learned image codec + channel coding}} \\
MS-ILLM+LDPC~\cite{muckley2023improving} & \latencycell{0.0305}{\tablegain}{1.25} & \latencycell{0.0410}{\tablecost}{1.71} & \latencycell{0.0715}{\tablecost}{1.32} \\
ELIC+LDPC~\cite{he2022elic} & \latencycell{0.0825}{\tablegain}{3.38} & \latencycell{0.0568}{\tablecost}{1.24} & \latencycell{0.1393}{\tablegain}{1.47} \\
PerCo+LDPC~\cite{careil2024perco} & \latencycell{0.1931}{\tablegain}{7.91} & \latencycell{1.0765}{\tablegain}{15.34} & \latencycell{1.2695}{\tablegain}{13.42} \\
StableCodec+LDPC~\cite{zhang2025stablecodec} & \latencycell{0.0571}{\tablegain}{2.34} & \latencycell{0.1062}{\tablegain}{1.51} & \latencycell{0.1633}{\tablegain}{1.73} \\
\tablegroupsep
\multicolumn{4}{@{}l}{\textit{NN-based JSCC}} \\
DeepJSCC~\cite{bourtsoulatze2019deep} & \latencycell{0.0074}{\tablecost}{3.30} & \latencycell{0.0096}{\tablecost}{7.31} & \latencycell{0.0172}{\tablecost}{5.50} \\
SwinJSCC~\cite{yang2024swinjscc} & \latencycell{0.0104}{\tablecost}{2.34} & \latencycell{0.0109}{\tablecost}{6.43} & \latencycell{0.0213}{\tablecost}{4.43} \\
NTSCC~\cite{dai2022ntscc} & \latencycell{0.0263}{\tablegain}{1.08} & \latencycell{0.0146}{\tablecost}{4.80} & \latencycell{0.0409}{\tablecost}{2.31} \\
MambaJSCC~\cite{wu2024mambajscc} & \latencycell{0.0158}{\tablecost}{1.54} & \latencycell{0.0169}{\tablecost}{4.15} & \latencycell{0.0328}{\tablecost}{2.89} \\
\tablegroupsep
\multicolumn{4}{@{}l}{\textit{Generative JSCC}} \\
DiffJSCC~\cite{yang2024diffusion} & \latencycell{\textbf{0.0045}}{\tablecost}{5.48} & \latencycell{3.3994}{\tablegain}{48.43} & \latencycell{3.4038}{\tablegain}{35.98} \\
TF-DJSCC~\cite{shunpu2025enabling} & \latencycell{0.1342}{\tablegain}{5.50} & \latencycell{\underline{0.3829}}{\tablegain}{5.46} & \latencycell{\underline{0.5172}}{\tablegain}{5.47} \\
HiFi-DiffCom~\cite{wang2024diffcom} & \latencycell{\underline{0.0104}}{\tablecost}{2.34} & \latencycell{120.2}{\tablegain}{1712} & \latencycell{120.2}{\tablegain}{1271} \\
\tablereferencerow
\textbf{OSD-JSCC-P} & 0.0244 & \textbf{0.0702} & \textbf{0.0946} \\
\bottomrule
\end{tabular*}
\end{table}

Table~\ref{tab:latency} compares the per-image encoding and decoding times at a batch size of one. We can observe that OSD-JSCC-P decodes an image in 70~ms, which is 48$\times$ faster than DiffJSCC, 5.5$\times$ faster than TF-DJSCC and more than three orders of magnitude faster than HiFi-DiffCom. Its total latency is comparable to that of the separation-based schemes with learned codecs and lower than that of the generative codecs PerCo and StableCodec. These results demonstrate the latency advantage of one-step diffusion.

\subsection{Ablation Studies}
\label{sec:ablation}

To validate the use of a deterministic latent in OSD-JSCC-P, we evaluate our single-rate OSD-JSCC model~\cite{tang2026osdjscc}, which uses a stochastic diffusion state. For the same received signal, we feed either a sampled state or the predicted mean $\bm{\mu}$ to the U-Net. As shown in Table~\ref{tab:latent}, using the mean gives the same PSNR of 22.44~dB at 0~dB and improves PSNR by 0.02 and 0.04~dB at 10 and 20~dB, respectively. LPIPS also decreases slightly at all three SNRs. These results support using the deterministic latent in~\eqref{eq:state} directly as the U-Net input in OSD-JSCC-P.

\begin{table}[!t]
\centering
\tablelayout
\caption{PSNR and LPIPS of single-rate OSD-JSCC on Kodak with a sampled diffusion state or the predicted mean as input to the U-Net.}
\label{tab:latent}
\begin{tabular*}{\columnwidth}{@{\extracolsep{\fill}}ccccc@{}}
\toprule
\multirow{2}{*}{\textbf{SNR (dB)}} & \multicolumn{2}{c}{\textbf{PSNR (dB)} $\uparrow$} & \multicolumn{2}{c@{}}{\textbf{LPIPS} $\downarrow$} \\
\cmidrule[0.3pt](lr){2-3}\cmidrule[0.3pt](lr){4-5}
 & Sampled & Mean & Sampled & Mean \\
\midrule
0 & 22.44 & 22.44 & 0.1846 & \textbf{0.1844} \\
10 & 25.05 & \textbf{25.07} & 0.0990 & \textbf{0.0985} \\
20 & 26.05 & \textbf{26.09} & 0.0771 & \textbf{0.0764} \\
\bottomrule
\end{tabular*}
\tablenote{Bold marks the better value for each metric at a given SNR.}
\end{table}

\begin{figure}[t]
\centering
\includegraphics[width=\columnwidth]{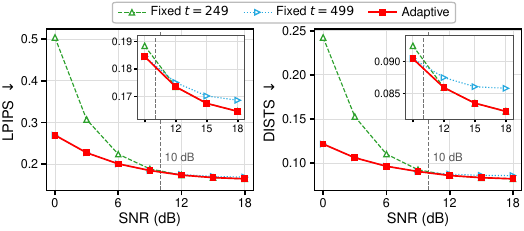}
\caption{Ablation of the timestep selection for OSD-JSCC-P on Kodak, averaged over the six rates.}
\label{fig:timestep_policy}
\end{figure}

\autoref{fig:timestep_policy} compares the adaptive timestep in~\eqref{eq:routing} with two fixed timesteps for OSD-JSCC-P on Kodak, where the results are averaged over the six rates. We can observe that a fixed timestep of 249 degrades sharply at low SNRs, e.g., its LPIPS at 0~dB is 0.50 compared with 0.27 for $t=499$, while a fixed timestep of 499 loses perceptual quality at high SNRs. This is because the mild refinement at $t=249$ cannot remove the strong distortion of a noisy latent, whereas the strong refinement at $t=499$ alters the reliable content of a clean one. The two curves cross between 9 and 12~dB at every rate, which agrees with the threshold $\gamma_0(\rho_j)=10$~dB selected for all six rates on the validation crops (see the supplementary material). As a result, the adaptive timestep achieves the better of the two at every SNR and every rate.

To evaluate the contribution of each conditioning module, we remove one module at a time and train each variant from scratch in Stage~I. As shown in Table~\ref{tab:module_ablation}, SNR modulation reduces the required SNR by about 0.6~dB at matched LPIPS or DISTS in single-rate OSD-JSCC, while the semantic tokens improve LPIPS at the expense of DISTS. For OSD-JSCC-P, the rate embedding improves both perceptual metrics on average across the six CBRs. The semantic and reliability tokens mainly improve DISTS. In particular, removing the semantic tokens increases the required SNR by 1.07~dB at matched DISTS, with a saving of only 0.12~dB at matched LPIPS. With all three modules, OSD-JSCC-P thus achieves the lowest BD-SNR for DISTS while remaining close to the best variant for LPIPS. This result demonstrates the advantage of combining the rate embedding with the semantic and reliability tokens in OSD-JSCC-P.

Table~\ref{tab:modulation} compares the used AdaGN with FiLM~\cite{perez2018film} and the attention-feature (AF) module of ADJSCC~\cite{xu2022wireless} in the latent JSCC codec. All three variants use the SNR at the encoder and both the SNR and the CBR at the decoder. AdaGN modulates features at 20 normalization layers, while FiLM and AF modulate the outputs of 12 blocks. At matched DISTS, FiLM and AF require 0.24 and 1.12~dB more SNR than AdaGN, respectively. AdaGN also requires the lowest SNR at matched LPIPS, although FiLM saves 0.28~dB at matched PSNR. Given these perceptual gains, we use AdaGN in OSD-JSCC-P, where it accounts for about 2\% of the trainable parameters.
\begin{table}[t]
\centering
\tablelayout
\caption{Ablation of the conditioning modules on Kodak in terms of BD-SNR (dB) relative to the shaded full model in each group. }
\label{tab:module_ablation}
\newcommand{\yes}{\tablegain{\checkmark}}
\newcommand{\no}{\tablecost{$\times$}}
\begin{tabular*}{\columnwidth}{@{\extracolsep{\fill}}ccccrr@{}}
\toprule
\multicolumn{4}{@{}c}{\textbf{Conditioning modules}} & \multicolumn{2}{c@{}}{\textbf{BD-SNR (dB)} $\downarrow$} \\
\cmidrule[0.3pt](lr){1-4}\cmidrule[0.3pt](lr){5-6}
SNR mod. & Rate emb. & Semantic tokens & Rel. token & LPIPS & DISTS \\
\midrule
\multicolumn{6}{@{}l}{\textbf{Single-rate OSD-JSCC}} \\
\tablereferencerow
\yes & -- & \yes & \yes & \textbf{0.00} & \underline{0.00} \\
\no & -- & \yes & \yes & $+$0.66 & $+$0.58 \\
\yes & -- & \no & \yes & \underline{$+$0.25} & \textbf{\boldmath$-$0.38} \\
\tablegroupsep
\multicolumn{6}{@{}l}{\textbf{OSD-JSCC-P}} \\
\tablereferencerow
\yes & \yes & \yes & \yes & 0.00 & \textbf{0.00} \\
\yes & \no & \yes & \yes & $+$0.16 & $+$0.64 \\
\yes & \yes & \no & \yes & \textbf{\boldmath$-$0.12} & $+$1.07 \\
\yes & \yes & \yes & \no & \underline{$-$0.06} & \underline{$+$0.44} \\
\bottomrule
\end{tabular*}
\end{table}

\begin{table}[t]
\centering
\tablelayout
\caption{Comparison of modulation methods for SNR and receiver-side rate conditioning in OSD-JSCC-P on Kodak in terms of BD-SNR (dB) relative to AdaGN. }
\label{tab:modulation}
\begin{tabular*}{\columnwidth}{@{\extracolsep{\fill}}llrrrr@{}}
\toprule
 & & & \multicolumn{3}{c@{}}{\textbf{BD-SNR (dB)} $\downarrow$} \\
\cmidrule[0.3pt](lr){4-6}
\textbf{Module} & \textbf{Mod. features} & \textbf{Params (M)} & PSNR & LPIPS & DISTS \\
\midrule
\tablereferencerow
AdaGN (ours) & 20 norm. layers & 2.43 & \underline{0.00} & \textbf{0.00} & \textbf{0.00} \\
FiLM~\cite{perez2018film} & 12 block outputs & 1.45 & \textbf{\boldmath$-$0.28} & \underline{$+$0.21} & \underline{$+$0.24} \\
AF~\cite{xu2022wireless} & 12 block outputs & 0.52 & $+$0.08 & $+$0.83 & $+$1.12 \\
\bottomrule
\end{tabular*}
\end{table}

\subsection{Over-the-Air Prototype}
\label{sec:ota}

\begin{figure*}[!t]
\centering
\includegraphics[width=\textwidth]{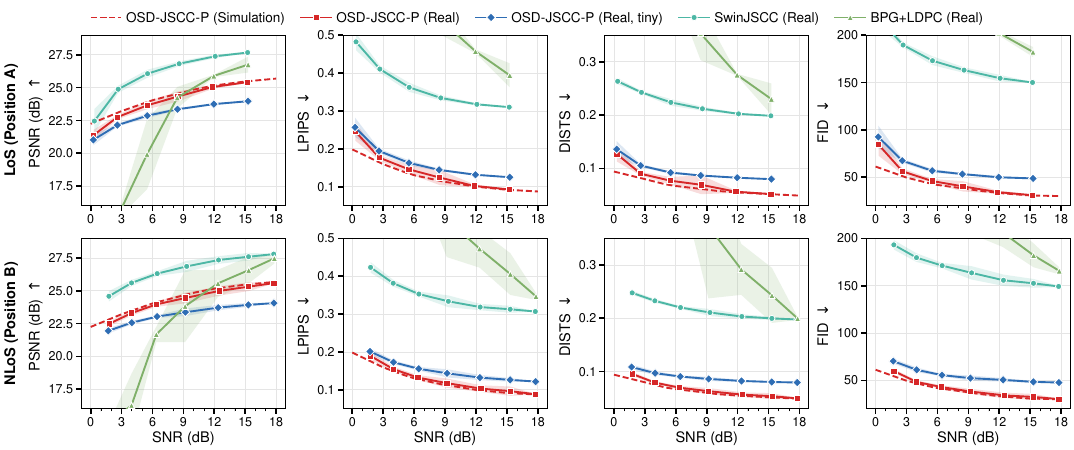}
\caption{Performance comparison on Kodak over the prototype link at Position A (top) and Position B (bottom) without retransmissions.}
\label{fig:ota10}
\end{figure*}

\begin{figure}[!t]
\centering
\includegraphics[width=\columnwidth]{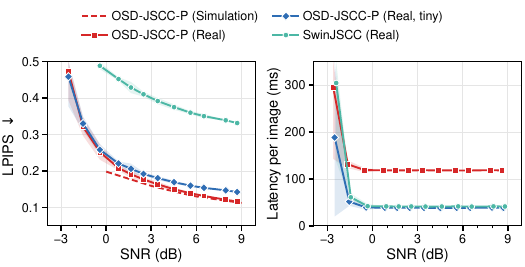}
\caption{LPIPS and end-to-end latency on Kodak at Position A with retransmissions.}
\label{fig:ota_arq}
\end{figure}

\begin{figure}[!t]
\centering
\includegraphics[width=\columnwidth]{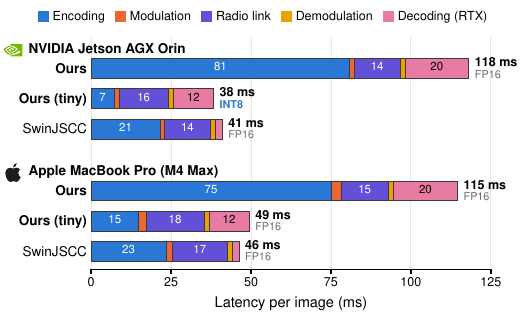}
\caption{Breakdown of the median end-to-end latency per image at Position A, where each image is transmitted once.}
\label{fig:ota_latency}
\end{figure}

We test the prototype of Section~\ref{sec:deployment} at the two office positions shown in \autoref{fig:ota_layout}. With the receiver fixed, we place the transmitter at Position A for a 1~m line-of-sight (LoS) link or at Position B in the opposite corner for a non-line-of-sight (NLoS) link. In these tests, OSD-JSCC-P transmits the first four layers of each Kodak image at a CBR of $1/96$. SwinJSCC and BPG+LDPC use the same packet format and SNR estimates. We use the Kvazaar HEVC encoder\footnote{\url{https://github.com/ultravideo/kvazaar}} for BPG.

In \autoref{fig:ota10}, we compare OSD-JSCC-P with SwinJSCC and BPG+LDPC over the LoS and NLoS links without retransmissions. The JSCC receiver sets missing symbols to zero. When plotted against the estimated SNR, the measured PSNR, LPIPS, DISTS and FID of OSD-JSCC-P closely follow its AWGN simulation at both positions. Near 0~dB at Position A, OSD-JSCC-P degrades gradually despite a packet loss rate of about 4\%, while BPG+LDPC exhibits a sharp drop in quality. SwinJSCC achieves higher PSNR at high SNRs, but OSD-JSCC-P achieves lower LPIPS, DISTS and FID across the tested SNRs. These results demonstrate that the AWGN-trained OSD-JSCC-P retains its perceptual advantage on both the LoS and NLoS links when using the estimated SNR.

\autoref{fig:ota_arq} shows the effect of allowing up to eight retransmissions per lost packet at Position A. The receiver recovers all packets of every test image down to about $-1.5$~dB, and the measured LPIPS of OSD-JSCC-P stays close to the AWGN simulation down to about 0~dB. Retransmissions are rare above 1~dB, where the latency per image is nearly constant. These results show that retransmission enables complete image delivery even below 0~dB, at the cost of increased latency as the SNR falls.

\autoref{fig:ota_latency} compares the end-to-end latency per image at Position A without retransmissions. With the Jetson transmitter, encoding takes 81~ms for OSD-JSCC-P, compared with 20~ms for one-step decoding at the receiver. With its lightweight encoder and pruned decoder, OSD-JSCC-P (tiny) reduces the latency from 118 to 38~ms with the Jetson transmitter and from 115 to 49~ms with the M4 Max transmitter. SwinJSCC takes 41 and 46~ms with the same transmitters, respectively. These results demonstrate that the lightweight model retains its perceptual advantage over SwinJSCC at comparable end-to-end latency with either transmitter.

\section{Conclusion}
\label{sec:conclusion}
In this paper, we have proposed OSD-JSCC-P, a one-step diffusion-based JSCC framework for progressive wireless image transmission. Specifically, the transmitter encodes each image into six layers in a single pass, enabling the receiver to reconstruct the image from the first layer alone and progressively recover finer details as additional layers are received. To refine the estimated latent features in a single diffusion step, the receiver adaptively selects the denoising strength according to the number of received layers and the channel SNR. Simulation results on Kodak and CLIC2020 demonstrate that a single OSD-JSCC-P model outperforms the baselines in perceptual quality across six CBRs ranging from $1/768$ to $1/48$. In particular, OSD-JSCC-P achieves a $48\times$ decoding speedup over DiffJSCC when reconstructing Kodak images from the first four layers. Furthermore, we have developed, to the best of our knowledge, the first real-time diffusion-based JSCC prototype for wireless image transmission. Over-the-air experiments on a 2.4~GHz OFDM link demonstrate that OSD-JSCC-P achieves superior perceptual quality compared with SwinJSCC. With a Jetson device serving as the transmitter, OSD-JSCC-P (tiny) achieves a end-to-end latency of 38~ms per image, demonstrating its feasibility for real-time wireless image transmission.


\clearpage
\begingroup\hypersetup{pdfview=Fit}\pdfbookmark[0]{Supplementary Material}{supplement}\endgroup
\setcounter{section}{0}
\setcounter{subsection}{0}
\setcounter{equation}{0}
\setcounter{figure}{0}
\setcounter{table}{0}
\setcounter{footnote}{0}
\renewcommand{\theHsection}{supp.\arabic{section}}
\renewcommand{\theHfigure}{supp.\arabic{figure}}
\renewcommand{\theHtable}{supp.\arabic{table}}
\renewcommand{\theHequation}{supp.\arabic{equation}}
\makeatletter
\let\maketitle\makeSupplementTitle
\let\@maketitle\originalTitleBlock
\makeatother
\renewcommand{\thesection}{S-\Roman{section}}
\renewcommand{\thefigure}{S\arabic{figure}}
\renewcommand{\thetable}{S-\Roman{table}}
\renewcommand{\theequation}{S\arabic{equation}}

\title{Supplementary Material for ``OSD-JSCC-P: Progressive Joint Source--Channel Coding with One-Step Diffusion''}

\author{Shunpu~Tang and Qianqian~Yang}

\maketitle

\begin{abstract}
In this supplementary material, we provide the details of the datasets, the training schedule, and the baseline configurations used to evaluate OSD-JSCC-P for progressive image transmission.
Specifically, we show on DIV2K validation crops that the same signal-to-noise ratio (SNR) threshold of 10~dB can be used to select the diffusion timestep at all six transmission rates.
Moreover, we present a lightweight variant, termed OSD-JSCC-P (tiny), which distills the source encoder into a smaller network and progressively prunes the image decoder.
For a $768\times512$ image on an RTX Pro 6000 GPU, OSD-JSCC-P (tiny) accelerates the transmitter by a factor of 5.3 and the VAE decoder by a factor of 2.5 compared with the full model.
Furthermore, visual comparisons on CLIC2020 images and two additional photographs show that OSD-JSCC-P preserves fine details.
\end{abstract}

\section{Datasets}
\label{sec:supp_data}

As listed in Table~\ref{tab:supp_data}, the training set consists of 14{,}046 natural images collected from six public sources, i.e., the 2K photographs of Flickr2K and DIV2K~\cite{supp-agustsson2017ntire}, the professional photographs of CLIC2020 and CLIC2021 with resolutions of up to 2K, and 10{,}000 high-resolution photographs of LSDIR~\cite{supp-li2023lsdir}. For each source, the images are taken in the sorted order of the file names. Moreover, the 100 images of the DIV2K validation split are excluded from the training set and serve as the validation set, which is used for checkpoint selection and for the timestep threshold selection in Section~\ref{sec:supp_routing}.

For testing, we adopt two datasets that do not overlap with the training set. Specifically, Kodak contains 24 uncompressed images of $768\times512$ pixels and is widely used to evaluate image compression and transmission. The CLIC2020 test set contains 428 images with resolutions of up to 2K, among which 178 are captured by mobile phones and 250 by professional cameras, which allows us to evaluate the performance on high-resolution images. In addition, for the visual comparisons in Section~\ref{sec:supp_visual}, we use two photographs that do not belong to any dataset, both of which are cropped to $1536\times2304$ pixels.

\section{Training and Evaluation Details}
\label{sec:supp_experiments}

\subsection{Model and Training Schedule}

\begin{table}[!ht]
\centering
\caption{Composition of the training set.}
\label{tab:supp_data}
\setlength{\tabcolsep}{4pt}
\begin{tabular*}{\columnwidth}{@{\extracolsep{\fill}}lrl@{}}
\toprule
Source & Images & Content \\
\midrule
Flickr2K & 2{,}560 & 2K photographs \\
DIV2K (training split)~\cite{supp-agustsson2017ntire} & 800 & 2K photographs \\
CLIC2020 professional (training split) & 585 & Up to 2K photographs \\
CLIC2020 professional (validation split) & 41 & Up to 2K photographs \\
CLIC2021 test & 60 & Up to 2K photographs \\
LSDIR~\cite{supp-li2023lsdir} & 10{,}000 & \shortstack[l]{High-resolution\\photographs} \\
\midrule
Total & 14{,}046 & \\
\bottomrule
\end{tabular*}
\end{table}

The JSCC encoder outputs $C_{\max}=32$ feature channels at a resolution of $H/16\times W/16$, which are divided into $L=6$ successive layers with 2, 2, 4, 8, 8, and 8 channels, respectively. A prefix of $c$ channels yields a channel bandwidth ratio (CBR) of $\rho=c/1536$, and hence the first four layers give a CBR of $1/96$, which matches that of the single-rate model used for initialization. During training, we sample the prefix length uniformly for each mini-batch and the training SNR uniformly from $[0,20]$~dB. Moreover, we use $K=4$ semantic tokens, LoRA ranks of 32 for the U-Net and 16 for the VAE decoder, and loss weights of $\lambda_{\mathrm{CLIP}}=0.1$, $\lambda_{\mathrm{a}}=1$, and $\lambda_{\mathrm{adv}}=0.1$.

During training, each image is randomly cropped to $512\times512$ or $1024\times1024$ pixels, flipped horizontally with a probability of 0.5, and scaled to $[-1,1]$, where images smaller than the crop size are first upsampled by bicubic interpolation. The best checkpoint of each stage is selected on the center crops of 50 validation images, which are transmitted at an SNR of 10~dB at each of the six rates.

Table~\ref{tab:supp_full_schedule} summarizes the training schedule over the AWGN channel. In Stage~I, we adopt the Adam optimizer with a batch size of 8. In Stage~II, the crop size is increased after 20k updates, and the learning rate decays over the full 25k updates. In Stage~III, the higher learning rate is applied to the LoRA of the VAE decoder, while the lower one is applied to the other trainable modules. After that, we fine-tune a copy of the model over the block Rayleigh fading channel for 5k updates. All models are trained on a single NVIDIA RTX Pro 6000 GPU.

\begin{table}[!t]
\centering
\caption{Training schedule for OSD-JSCC-P over AWGN. Crop sizes are in pixels.}
\label{tab:supp_full_schedule}
\begin{tabular*}{\columnwidth}{@{\extracolsep{\fill}}lllc@{}}
\toprule
Stage & Updates & Crop size & Learning rate \\
\midrule
I & 15k & $512\times512$ & $10^{-4}\to10^{-5}$ \\
\multirow{2}{*}{II} & 20k & $512\times512$ & \multirow{2}{*}{$5\times10^{-5}\to5\times10^{-6}$} \\
 & 5k & $1024\times1024$ & \\
III & 1k & $1024\times1024$ & $5\times10^{-5},\ 10^{-5}$ \\
\bottomrule
\end{tabular*}
\end{table}

\subsection{Timestep Threshold Selection}
\label{sec:supp_routing}

The threshold $\gamma_0(\rho_j)$ used for timestep selection in the main paper is determined after Stage~I. Specifically, for each of the six rates, we decode 40 center crops of $512\times512$ pixels from the DIV2K validation split at SNRs of 0, 5, 10, 15, and 20~dB, once with the timestep fixed to 249 and once with it fixed to 499, and evaluate the sum of LPIPS and DISTS. Then, among the candidate thresholds $\{0,5,10,15,20,\infty\}$~dB, we select the one that minimizes this score summed over the five SNRs, where the 10~dB threshold of the single-rate model is retained in case of a tie.

In Table~\ref{tab:supp_routing}, we present the resulting scores. From the table, we can observe that $t=499$ performs better at 0 and 5~dB, while $t=249$ performs better from 10~dB upward at every rate. Therefore, the selected threshold is 10~dB for all six rates. Notably, the two timesteps achieve nearly the same score at 10~dB, e.g., 0.652 versus 0.653 at $\mathrm{CBR}=1/768$, which indicates that the crossover lies close to this SNR at every rate. These results demonstrate that a single threshold of 10~dB suffices for timestep selection across all six rates.

\begin{table}[!t]
\centering
\caption{LPIPS$+$DISTS on DIV2K validation crops with a fixed timestep after Stage~I, where bold marks the better timestep and $\gamma_0$ is the selected threshold.}
\label{tab:supp_routing}
\setlength{\tabcolsep}{4pt}
\begin{tabular*}{\columnwidth}{@{\extracolsep{\fill}}cccccccc@{}}
\toprule
 & & \multicolumn{5}{c}{SNR (dB)} & \\
\cmidrule(lr){3-7}
CBR & $t$ & 0 & 5 & 10 & 15 & 20 & $\gamma_0$ (dB) \\
\midrule
\multirow{2}{*}{$1/768$} & 249 & 1.245 & 0.966 & \textbf{0.652} & \textbf{0.634} & \textbf{0.631} & \multirow{2}{*}{10} \\
 & 499 & \textbf{0.785} & \textbf{0.673} & 0.653 & 0.658 & 0.655 &  \\
\midrule
\multirow{2}{*}{$1/384$} & 249 & 1.239 & 0.879 & \textbf{0.453} & \textbf{0.434} & \textbf{0.430} & \multirow{2}{*}{10} \\
 & 499 & \textbf{0.577} & \textbf{0.479} & 0.463 & 0.465 & 0.459 &  \\
\midrule
\multirow{2}{*}{$1/192$} & 249 & 1.172 & 0.654 & \textbf{0.318} & \textbf{0.302} & \textbf{0.299} & \multirow{2}{*}{10} \\
 & 499 & \textbf{0.443} & \textbf{0.351} & 0.322 & 0.315 & 0.308 &  \\
\midrule
\multirow{2}{*}{$1/96$} & 249 & 0.937 & 0.300 & \textbf{0.173} & \textbf{0.147} & \textbf{0.135} & \multirow{2}{*}{10} \\
 & 499 & \textbf{0.315} & \textbf{0.224} & 0.176 & 0.159 & 0.149 &  \\
\midrule
\multirow{2}{*}{$1/64$} & 249 & 0.852 & 0.266 & \textbf{0.164} & \textbf{0.143} & \textbf{0.134} & \multirow{2}{*}{10} \\
 & 499 & \textbf{0.289} & \textbf{0.209} & 0.167 & 0.154 & 0.149 &  \\
\midrule
\multirow{2}{*}{$1/48$} & 249 & 0.804 & 0.246 & \textbf{0.160} & \textbf{0.141} & \textbf{0.132} & \multirow{2}{*}{10} \\
 & 499 & \textbf{0.276} & \textbf{0.202} & 0.162 & 0.151 & 0.147 &  \\
\bottomrule
\end{tabular*}
\end{table}

\subsection{Evaluation and Baselines}

\par \textbf{Evaluation.} Unless otherwise stated, we evaluate all schemes on Kodak and CLIC2020 at SNRs from 0 to 18~dB with a step of 3~dB. For OSD-JSCC-P, the results at all six CBRs are obtained from a single transmission by decoding the corresponding prefix of the layered codeword, whereas each baseline is evaluated separately at each CBR. Over the AWGN channel, each test image is transmitted once at each SNR. Over the block Rayleigh fading channel, the channel coefficient remains constant within each layer and is drawn independently across layers, and the receiver applies the LMMSE equalizer with perfect knowledge of the channel coefficients, as described in the system model of the main paper. Since the reconstruction depends on the fading realization, each test image is transmitted three times at each SNR, and the metrics are averaged over all transmissions.

\noindent\textbf{Metrics.} We evaluate the reconstructed images in terms of both distortion and perceptual quality.
\begin{itemize}
\item \textit{Distortion metrics.} PSNR measures the pixel-wise mean squared error between the reconstructed and original images, and MS-SSIM~\cite{supp-wang2003multiscale} measures their structural similarity across multiple scales. For both metrics, a higher value indicates a lower distortion.
\item \textit{Perceptual metrics.} LPIPS~\cite{supp-zhang2018lpips} measures the distance between the deep features of the reconstructed and original images, and DISTS~\cite{supp-ding2022dists} combines the structure and texture similarity of deep features. PieAPP~\cite{supp-prashnani2018pieapp} predicts the perceptual error learned from pairwise human preferences. Moreover, FID~\cite{supp-heusel2017gans} measures the distance between the feature distributions of the reconstructed and original images, which reflects the realism of the reconstructions. For all perceptual metrics, a lower value indicates a better perceptual quality.
\end{itemize}
PSNR, MS-SSIM, LPIPS, DISTS, and PieAPP are computed on each full image after cropping and then averaged over the dataset, while FID is computed on $256\times256$ patches extracted on two non-overlapping grids.

In total, we compare OSD-JSCC-P with 13 baselines, which are divided into the following three groups.

\par \textbf{Separation-based schemes.} These schemes first compress the image into a bitstream and then protect it with a channel code.
\begin{itemize}
\item \textit{Source codecs.} For the source codec, we consider six codecs in three categories. The classical codecs are BPG~\cite{supp-bellard2018bpg} and VTM, the reference software of H.266/VVC~\cite{supp-vvc_overview}. The learned codec ELIC~\cite{supp-he2022elic} is optimized for rate--distortion performance. The remaining three are generative codecs optimized for perceptual quality, where MS-ILLM~\cite{supp-muckley2023improving} is trained adversarially with a discriminator that acts as an implicit local likelihood model, while PerCo~\cite{supp-careil2024perco} and StableCodec~\cite{supp-zhang2025stablecodec} reconstruct the image with multi-step and one-step diffusion, respectively. Note that StableCodec is built on the same SD-Turbo backbone as OSD-JSCC-P. Specifically, we adopt BPG 0.9.8\footnote{\url{https://bellard.org/bpg/}} and VTM 23.14\footnote{\url{https://vcgit.hhi.fraunhofer.de/jvet/VVCSoftware_VTM}} in the intra coding mode. For the learned and generative codecs, we use the open-source implementations and pretrained weights of ELIC,\footnote{\url{https://github.com/VincentChandelier/ELIC-ReImplemetation}} MS-ILLM,\footnote{\url{https://github.com/facebookresearch/NeuralCompression}} PerCo,\footnote{\url{https://github.com/Nikolai10/PerCo}} and StableCodec.\footnote{\url{https://github.com/LuizScarlet/StableCodec}}
\item \textit{Channel coding and modulation.} The bitstream of each codec is encoded by the 5G NR LDPC code~\cite{supp-richardson2018design} and mapped to QAM symbols. The channel coding and modulation are implemented with the open-source library Sionna~\cite{supp-hoydis2022sionna},\footnote{\url{https://github.com/NVlabs/sionna}} where the bitstream is segmented into LDPC code blocks, the coded bits are mapped to Gray-labeled QPSK, 16-QAM, or 64-QAM symbols, and the receiver computes the log-likelihood ratios with a soft demapper and decodes each block by belief propagation with 20 iterations.
\item \textit{MCS selection.} At each SNR, the QAM order and the LDPC code rate follow the modulation and coding scheme (MCS) table of 5G NR, i.e., Table~5.1.3.1-1 of 3GPP TS~38.214. Specifically, we compute the spectral efficiency $\log_2(1+\gamma/\Gamma)$ supported at the SNR $\gamma$ (in linear scale) with an SNR gap of $\Gamma=3$~dB, quantize it to the channel quality indicator (CQI) table, and adopt the MCS with the highest spectral efficiency that does not exceed the resulting CQI level. This gives QPSK at 0 and 3~dB, 16-QAM at 6 and 9~dB, and 64-QAM from 12~dB, with code rates from 0.25 to 0.75.
\item \textit{Rate selection and decoding failures.} Given the MCS, each codec transmits the largest bitstream among its quality levels whose coded symbols fit the channel-use budget, i.e., $\rho N$ complex symbols for an image of $N$ source dimensions. If no quality level fits the budget or the received bitstream cannot be decoded, the reconstruction is replaced with an image filled with the per-channel mean color of the source image. At the two lowest CBRs, the channel-use budget cannot accommodate the bitstreams of the separation-based schemes.
\end{itemize}

\par \textbf{Learned JSCC.} These schemes map the image directly to continuous-valued channel symbols. Specifically, SwinJSCC~\cite{supp-yang2024swinjscc}\footnote{\url{https://github.com/semcomm/SwinJSCC}} adopts Swin Transformer~\cite{supp-liu2021swin} backbones, NTSCC~\cite{supp-dai2022ntscc}\footnote{\url{https://github.com/wsxtyrdd/NTSCC_JSAC22}} allocates channel symbols according to the image content, and MambaJSCC~\cite{supp-wu2024mambajscc}\footnote{\url{https://github.com/Wireless3C-SJTU/MambaJSCC}} is built on a generalized state space model. Since these schemes produce fixed-length codewords, we train a separate model of each scheme for each of the six CBRs with the MSE loss, where the training SNR is sampled uniformly from $[0,20]$~dB. For the block Rayleigh fading channel, SwinJSCC is further fine-tuned under the same channel model as OSD-JSCC-P.

\par \textbf{Generative JSCC.} These schemes exploit generative priors to reconstruct the image at the receiver. DiffJSCC~\cite{supp-yang2024diffusion}\footnote{\url{https://github.com/mingyuyng/DiffJSCC}} leverages a pretrained diffusion model to enhance the realism of the image transmitted by a JSCC codec, and TF-DJSCC~\cite{supp-shunpu2025enabling} integrates a pretrained generative diffusion model into the transmission without additional training. We evaluate DiffJSCC at a CBR of $1/384$, and both DiffJSCC and TF-DJSCC at a CBR of $1/96$. HiFi-DiffCom~\cite{supp-wang2024diffcom}\footnote{\url{https://github.com/wsxtyrdd/diffcom}} uses the received channel signal as a condition to guide diffusion posterior sampling~\cite{supp-chungdiffusion}. In our evaluation, the received SwinJSCC signal at the same CBR serves as this condition, and HiFi-DiffCom is evaluated on Kodak. TokenCom~\cite{supp-qiao2025tokencom}\footnote{\url{https://github.com/liqiao19/TokenCom_Code}} encodes the image into discrete token indices with a VQGAN~\cite{supp-esser2021taming} tokenizer and transmits them with channel coding. At the receiver, the missing tokens are predicted by MaskGIT~\cite{supp-chang2022maskgit} before the image is decoded.

\section{OSD-JSCC-P (tiny)}
\label{sec:supp_tiny}

In this section, we present OSD-JSCC-P (tiny), which replaces the VAE encoder at the transmitter and the VAE decoder at the receiver of OSD-JSCC-P with lightweight networks. The latent adapter, the JSCC codec, and the one-step U-Net are inherited from OSD-JSCC-P and kept frozen. For notational convenience, we denote the lightweight encoder and decoder by $\mathcal{E}_{\mathrm{T}}$ and $\mathcal{D}_{\mathrm{T}}$, respectively.

\subsection{Lightweight Encoder}

\begin{table}[!t]
\centering
\caption{Comparison of the VAE encoder of SD-Turbo and the TAESD encoder.}
\label{tab:supp_encoder}
\begin{tabular*}{\columnwidth}{@{\extracolsep{\fill}}lll@{}}
\toprule
 & VAE encoder & TAESD encoder \\
\midrule
Parameters & 34.2M & 1.2M \\
Channels per stage & 128, 256, 512, 512 & 64, 64, 64, 64 \\
Residual blocks per stage & 2, 2, 2, 2 and 2 (middle) & 1, 3, 3, 3 \\
Normalization & Group normalization & None \\
Activation & SiLU & ReLU \\
Self-attention & One layer at $H/8\times W/8$ & None \\
Output & Mean and variance of $\bm{z}$ & $\bm{z}$ \\
\bottomrule
\end{tabular*}
\end{table}

In Table~\ref{tab:supp_encoder}, we compare the VAE encoder of SD-Turbo with the TAESD encoder. Both encoders downsample the image by a factor of 8 with three strided convolutions and output a four-channel latent, so that TAESD is compatible with the latent space of SD-Turbo without any change to the subsequent modules. Specifically, the VAE encoder is built from wide residual blocks with group normalization and a self-attention layer at the lowest resolution, and it outputs the mean and the variance of a Gaussian posterior, of which OSD-JSCC-P uses the mean. In contrast, the TAESD encoder keeps 64 channels at every resolution, adopts plain convolutional residual blocks with ReLU activations, contains neither normalization nor attention layers, and directly outputs the latent. As a result, the TAESD encoder has only 3.6\% of the parameters of the VAE encoder. Moreover, since it consists only of convolutions and ReLU activations, it is well suited to INT8 quantization.

However, TAESD is trained to approximate the VAE for image generation rather than for transmission. Therefore, directly replacing the VAE encoder without training degrades the reconstruction quality, e.g., LPIPS increases from 0.109 to 0.141 on Kodak at a CBR of $1/96$ and an SNR of 10~dB. To address this issue, we train $\mathcal{E}_{\mathrm{T}}$ as described in Section~\ref{sec:supp_train}.

\subsection{VAE Decoder Pruning}

\begin{table}[!t]
\centering
\caption{Channels of the VAE decoder before and after pruning.}
\label{tab:supp_decoder}
\begin{tabular*}{\columnwidth}{@{\extracolsep{\fill}}llcc@{}}
\toprule
Stage & Resolution & Original & Pruned \\
\midrule
Middle block and stage 1 & $H/8\times W/8$ & 512 & 512 \\
Stage 2 & $H/4\times W/4$ & 512 & 256 \\
Stage 3 & $H/2\times W/2$ & 256 & 128 \\
Stage 4 & $H\times W$ & 128 & 64 \\
\midrule
Parameters & & 49.5M & 31.5M \\
\bottomrule
\end{tabular*}
\end{table}

The VAE decoder consists of a middle block and four stages with three residual blocks each, where each of the first three stages ends with an upsampling layer. Since most of its computation is spent at the three highest resolutions, we halve the number of channels in the last three stages while keeping the middle block and the first stage unchanged, as listed in Table~\ref{tab:supp_decoder}. It is important to note that the pruned decoder preserves the architecture of the original one, and its weights are obtained by removing channels from the original weights rather than by training from scratch.

Specifically, the channels to keep are selected according to their importance in the original decoder. Each channel of the residual path of a stage is scored by the sum of the magnitudes of the scaling factors $|\gamma|$ of all group normalization layers that take this path as input, while each channel inside a residual block is scored by the product of the $|\gamma|$ of the second normalization layer and the $\ell_2$ norm of the weights in the subsequent convolution that read this channel. In both cases, we keep the channels with the highest scores while retaining the same number of channels in each of the 32 normalization groups, such that the group statistics remain close to those of the original decoder. Moreover, the convolutional LoRA of Stage~III is kept as a separate frozen branch during pruning, where the rows and columns of the removed channels are discarded, and it is merged into the decoder after training.

However, removing all channels at once causes a severe quality degradation that is difficult to recover. Therefore, we prune the decoder progressively, i.e., one resolution at a time from the highest to the lowest, and train the decoder for 500 steps after each pruning step. Since the channels of the pruned decoder are a subset of those of the original decoder, the original decoder can serve as a teacher whose features are directly comparable with those of the student. Denoting the outputs of the middle block and the four stages of the student and the teacher by $\bm{f}_b$ and $\bm{f}_b^{\mathrm{ref}}$, $b=0,\dots,4$, respectively, the pruning loss is formulated as
\begin{equation}
\mathcal{L}_{\mathrm{prune}} = \mathcal{L}_{\mathrm{S2}}
+ \bigl\|\hat{\bm{x}}-\hat{\bm{x}}^{\mathrm{ref}}\bigr\|_2^2
+ \sum_{b=0}^{4}\frac{\bigl\|\bm{f}_b-\bm{f}_b^{\mathrm{ref}}[\mathcal{K}_b]\bigr\|_2^2}{\bigl\|\bm{f}_b^{\mathrm{ref}}[\mathcal{K}_b]\bigr\|_2^2},
\label{eq:supp_prune}
\end{equation}
where $\mathcal{L}_{\mathrm{S2}}$ denotes the Stage~II loss in the main paper, $\hat{\bm{x}}$ and $\hat{\bm{x}}^{\mathrm{ref}}$ denote the images decoded by the student and the teacher from the same refined latent $\hat{\bm{z}}_0$, respectively, and $[\mathcal{K}_b]$ selects the kept channels. The refined latents are generated by the frozen OSD-JSCC-P, where the prefix length is drawn uniformly from the six layers and the SNR is drawn uniformly from $[0,20]$~dB.

\subsection{Training}
\label{sec:supp_train}

The lightweight variant is trained in three steps on the training set described in Section~\ref{sec:supp_data}, with $512\times512$ crops and a batch size of 8.

First, we distill the VAE encoder into $\mathcal{E}_{\mathrm{T}}$, which is initialized with the public TAESD weights. The distillation loss is given by
\begin{equation}
\mathcal{L}_{\mathrm{enc}} = \bigl\|\mathcal{E}_{\mathrm{T}}(\bm{x})-\bm{z}\bigr\|_2^2
+ \mathcal{L}_{\mathrm{S2}}\bigl(\mathcal{D}_{\mathrm{VAE}}(\mathcal{E}_{\mathrm{T}}(\bm{x})),\bm{x}\bigr),
\label{eq:supp_enc}
\end{equation}
where $\bm{z}=\mathcal{E}_{\mathrm{VAE}}(\bm{x})$ denotes the latent produced by the original encoder. The first term encourages $\mathcal{E}_{\mathrm{T}}$ to reproduce the latent on which the JSCC codec is trained, while the second term measures the error of this latent in the image domain through the frozen VAE decoder. The learning rate decays from $10^{-4}$ following a cosine schedule, and the checkpoint at 1.5k steps is selected on the validation set.

Second, we prune the VAE decoder as described above with a learning rate of $10^{-4}$, where the transmitter still adopts the VAE encoder.

Third, we jointly fine-tune $\mathcal{E}_{\mathrm{T}}$ and the pruned decoder $\mathcal{D}_{\mathrm{T}}$ through the complete link, i.e., the latent adapter, the JSCC encoder, the AWGN channel, the JSCC decoder, and the U-Net, which are kept frozen but pass the gradients back to $\mathcal{E}_{\mathrm{T}}$. In this step, the full OSD-JSCC-P serves as the teacher, which transmits the same image with the same prefix length, SNR, and noise realization. The joint loss is given by
\begin{equation}
\mathcal{L}_{\mathrm{joint}} = \mathcal{L}_{\mathrm{prune}} + \bigl\|\mathcal{E}_{\mathrm{T}}(\bm{x})-\bm{z}\bigr\|_2^2,
\label{eq:supp_joint}
\end{equation}
where $\hat{\bm{x}}^{\mathrm{ref}}$ and $\bm{f}_b^{\mathrm{ref}}$ in~\eqref{eq:supp_prune} now denote the output and the decoder features of the teacher link, respectively. This step runs for 3k steps with learning rates of $5\times10^{-5}$ for $\mathcal{E}_{\mathrm{T}}$ and $10^{-4}$ for $\mathcal{D}_{\mathrm{T}}$, both of which decay to one tenth of their initial values following a cosine schedule. In all three steps, we set the adversarial weight to $\lambda_{\mathrm{adv}}=0.1$, initialize the discriminator heads from those of OSD-JSCC-P, and select the checkpoint according to the mean DISTS over the six rates on the validation set.

\subsection{Deployment}

\begin{table}[!t]
\centering
\caption{Inference framework and precision of each device.}
\label{tab:supp_deploy}
\setlength{\tabcolsep}{2.5pt}
\begin{tabular*}{\columnwidth}{@{\extracolsep{\fill}}llll@{}}
\toprule
Device & Role & OSD-JSCC-P & OSD-JSCC-P (tiny) \\
\midrule
Jetson AGX Orin & Transmitter & TensorRT, FP16 & TensorRT, INT8 \\
MacBook Pro (M4 Max) & Transmitter & MLX, FP16 & Core ML, FP16 \\
RTX Pro 6000 & Receiver & TensorRT, FP16 & TensorRT, FP16 \\
\bottomrule
\end{tabular*}
\end{table}

\begin{figure}[!t]
\centering
\includegraphics[width=\columnwidth]{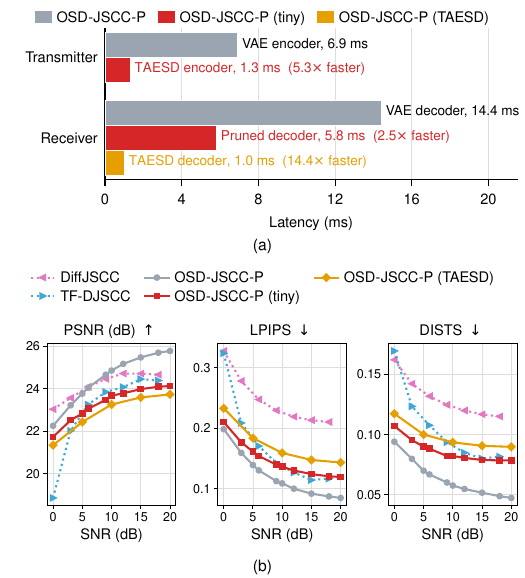}
\caption{Comparison of OSD-JSCC-P and its lightweight variants, where OSD-JSCC-P (TAESD) uses the TAESD encoder and the TAESD decoder. (a) Latency on the RTX Pro 6000 for a $768\times512$ image, measured with TensorRT in FP16. (b) Reconstruction quality on Kodak over the AWGN channel at a CBR of $1/96$, with DiffJSCC and TF-DJSCC as references.}
\label{fig:supp_latency}
\end{figure}

Table~\ref{tab:supp_deploy} summarizes the inference framework and precision of the two models on each device of the prototype. On the Jetson, the transmitter of OSD-JSCC-P (tiny), i.e., $\mathcal{E}_{\mathrm{T}}$, the latent adapter, and the JSCC encoder, is quantized to INT8 by the post-training quantization of TensorRT with entropy calibration, where the calibration set consists of 256 crops of $768\times512$ pixels from the DIV2K training split, each with an SNR drawn uniformly from $[0,20]$~dB.

In \autoref{fig:supp_latency}, we further compare the two models in terms of latency and reconstruction quality. For reference, we also include OSD-JSCC-P (TAESD), which replaces both the VAE encoder and the VAE decoder with their 1.2M-parameter TAESD counterparts, each of which is distilled from the corresponding network of OSD-JSCC-P. In \autoref{fig:supp_latency}(a), all latencies are measured on the same GPU, where the transmitter includes the source encoder, the latent adapter, and the JSCC encoder. From this figure, we can observe that the TAESD encoder accelerates the transmitter by $5.3\times$ and pruning accelerates the image decoder by $2.5\times$, while the TAESD decoder takes only 1.0~ms. In return, as shown in \autoref{fig:supp_latency}(b), OSD-JSCC-P (tiny) loses 0.5~dB in PSNR and 0.013 in DISTS compared with OSD-JSCC-P at an SNR of 0~dB, and the gap increases to 1.2~dB and 0.025 at 10~dB, since the lightweight networks limit the reconstruction quality at high SNRs. Nevertheless, OSD-JSCC-P (tiny) still achieves lower LPIPS and DISTS than DiffJSCC at all SNRs. Compared with TF-DJSCC, it achieves a lower DISTS at all SNRs and a lower LPIPS at SNRs up to 9~dB. In contrast, OSD-JSCC-P (TAESD) performs worse than OSD-JSCC-P (tiny) in all three metrics at every SNR, e.g., its DISTS is 0.094 versus 0.082 at 10~dB, whereas the pruned decoder takes only 4.8~ms more than the TAESD decoder. Therefore, we adopt the pruned decoder in OSD-JSCC-P (tiny). These results demonstrate that OSD-JSCC-P (tiny) reduces the latency of both the transmitter and the image decoder while still achieving better perceptual quality than DiffJSCC.

\section{Additional Visual Results}
\label{sec:supp_visual}

\begin{figure*}[!t]
\centering
\includegraphics[width=\textwidth]{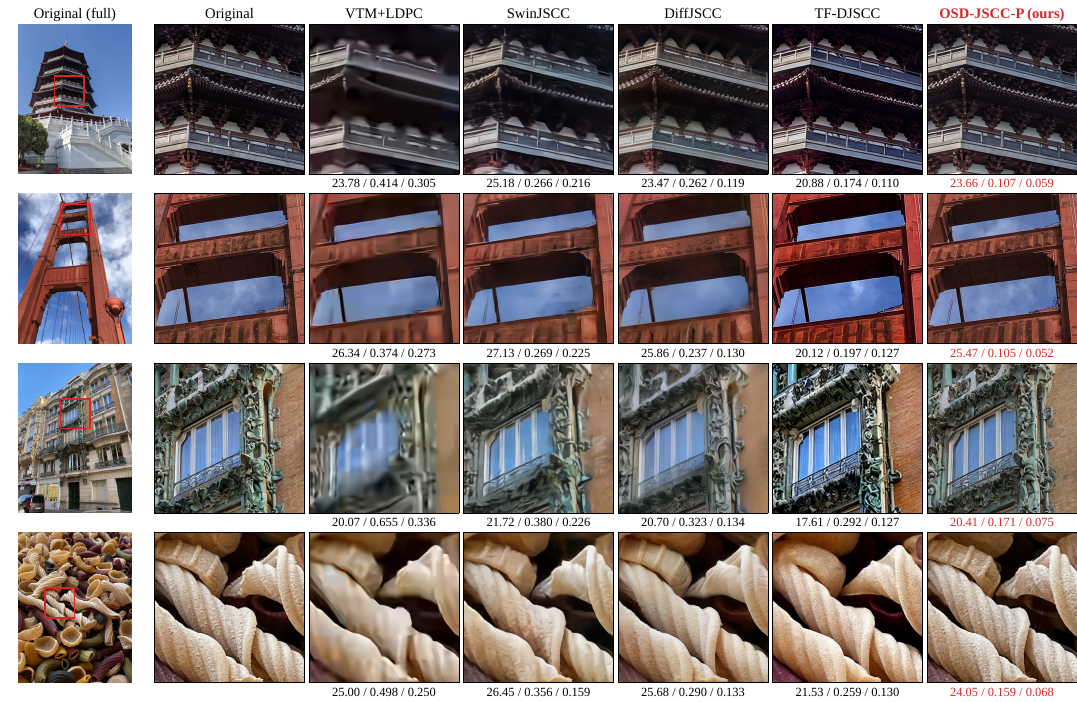}
\caption{Visual comparison on CLIC2020 over the AWGN channel at 0~dB.}
\label{fig:supp_clic_0db}
\end{figure*}

In \autoref{fig:supp_clic_0db}, we compare OSD-JSCC-P with VTM+LDPC, SwinJSCC, DiffJSCC, and TF-DJSCC on CLIC2020 over the AWGN channel at 0~dB. All comparisons in this section use a CBR of $1/96$. Each row shows the region marked in the original image, with PSNR (in dB), LPIPS, and DISTS reported for the full image. In the last row, OSD-JSCC-P preserves the rough surface of the twisted pasta, which appears smooth in the VTM+LDPC and SwinJSCC reconstructions. For this image, OSD-JSCC-P achieves a lower LPIPS than SwinJSCC (0.159 versus 0.356), although SwinJSCC achieves a higher PSNR (26.45 versus 24.05~dB). Across the four images shown, OSD-JSCC-P achieves the lowest LPIPS and DISTS among the five schemes.

\begin{figure*}[!t]
\centering
\includegraphics[width=\textwidth]{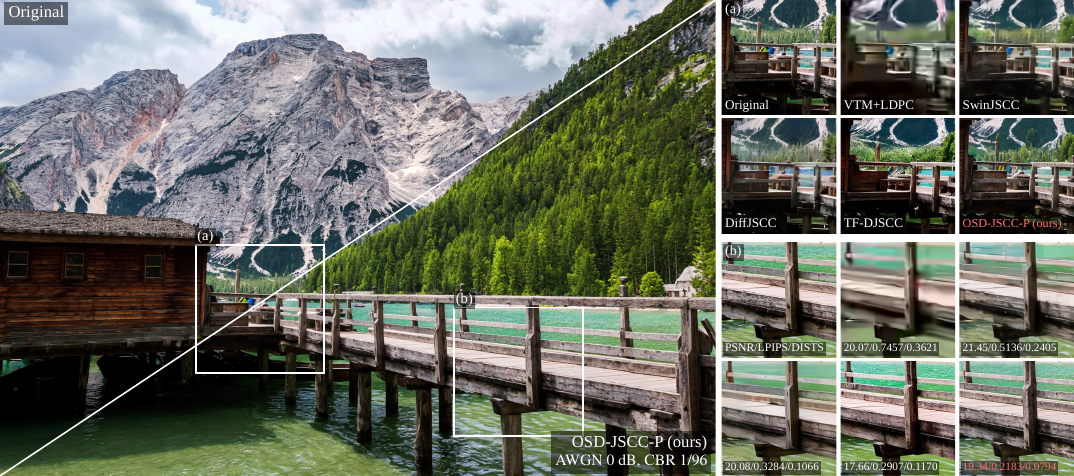}
\caption{Visual comparison on a CLIC2020 image over the AWGN channel at 0~dB.}
\label{fig:supp_alpinelake}
\end{figure*}

\begin{figure*}[!t]
\centering
\includegraphics[width=\textwidth]{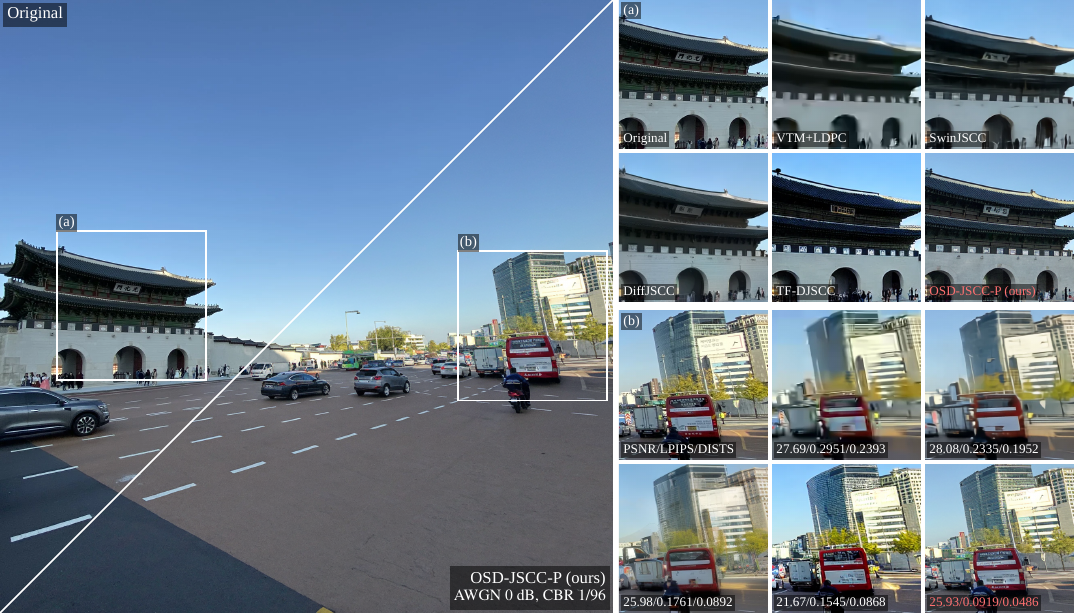}
\caption{Visual comparison over the AWGN channel at 0~dB.}
\label{fig:supp_palacegate}
\end{figure*}

In \autoref{fig:supp_alpinelake} and \autoref{fig:supp_palacegate}, we examine two high-resolution CLIC2020 images at 0~dB. The diagonal line separates the original and reconstructed portions of each image. The panels on the right compare the five schemes in the two marked regions. In \autoref{fig:supp_alpinelake}(b), OSD-JSCC-P preserves the grain of the wooden boards and the edges of the railing posts. In \autoref{fig:supp_palacegate}(b), it resolves the rows of windows behind the red bus, which are blurred in the SwinJSCC reconstruction.

\begin{figure*}[!t]
\centering
\includegraphics[width=\textwidth]{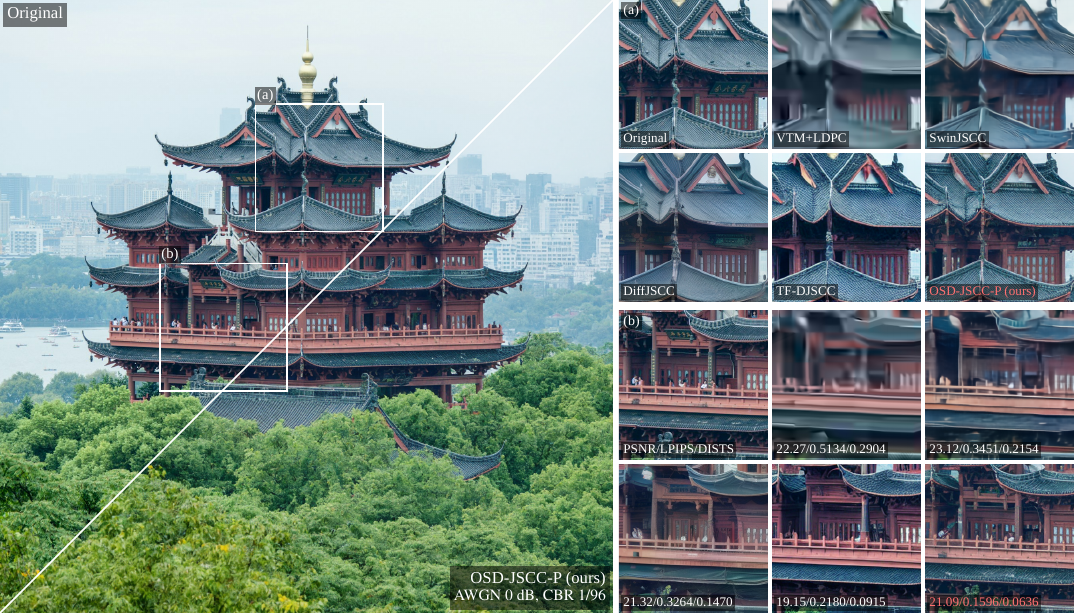}
\caption{Visual comparison on a photograph over the AWGN channel at 0~dB.}
\label{fig:supp_chenghuangge}
\end{figure*}

We further evaluate the five schemes at 0~dB on two photographs outside Kodak and CLIC2020, each cropped to $1536\times2304$ pixels. In \autoref{fig:supp_chenghuangge}(a), the rows of roof tiles follow the curved eaves in the OSD-JSCC-P reconstruction, while SwinJSCC smooths over the individual tiles. In \autoref{fig:supp_leifeng}(a), OSD-JSCC-P preserves the spacing of the columns on successive storeys of the pagoda. The passengers under the boat canopy also remain distinguishable in \autoref{fig:supp_leifeng}(b). These examples show that OSD-JSCC-P can preserve both repeated architectural details and small objects in high-resolution images at a CBR of $1/96$.


\twocolumn[{
\centering
\includegraphics[width=\textwidth]{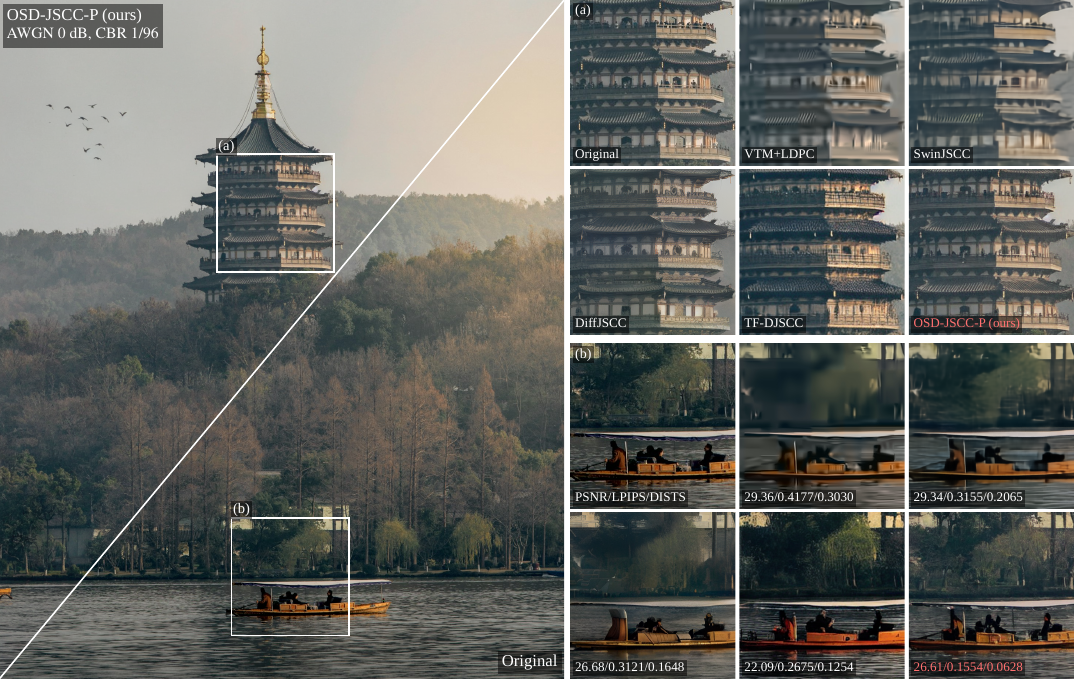}
\captionof{figure}{Visual comparison on a second photograph over the AWGN channel at 0~dB.}
\label{fig:supp_leifeng}
}]
\end{document}